\documentclass[12pt]{amsart}
\usepackage{amsmath}
\usepackage{amssymb}
\usepackage{amsthm}
\usepackage{mathrsfs}
\usepackage{comment}
\usepackage{hyperref}

\usepackage[all,cmtip]{xy}\usepackage{xcolor}
\usepackage{enumerate}
\usepackage{bm}
\usepackage{dsfont}
\usepackage{mathtools}
\usepackage[cal=euler]{mathalfa}
\usepackage[top=1in, bottom=1.25in, left=1.25in, right=1.25in]{geometry}
\usepackage{parskip}

\hypersetup{colorlinks=true,linkcolor=magenta,citecolor=blue}

\DeclareMathAlphabet{\mathpzc}{OT1}{pzc}{m}{it}

\theoremstyle{plain}
\newtheorem{theorem}{Theorem}[section]
\newtheorem*{theorem*}{Theorem}

\newtheorem{lemma}[theorem]{Lemma}
\newtheorem*{claim*}{Claim}
\newtheorem{proposition}[theorem]{Proposition}

\newtheorem{corollary}[theorem]{Corollary}

\theoremstyle{definition}
\newtheorem{definition}[theorem]{Definition}

\newtheorem{hypothesis}[theorem]{Hypothesis}
\newtheorem{example}[theorem]{Example}

\newtheorem{remark}[theorem]{Remark}

\numberwithin{equation}{section}
\numberwithin{figure}{section}

\newcommand{\Gal}{\mathrm{Gal}}

\newcommand{\ignore}[1]{}

\begin{document}

\title[Maximum sum-rank distance  codes]
{A skew polynomial framework for constructing linear maximum sum-rank distance  codes}

\author{S. Pumpl\"un}

\email{susanne.pumpluen@nottingham.ac.uk}

\address{School of Mathematical Sciences\\
University of Nottingham\\ University Park\\ Nottingham NG7 2RD\\
United Kingdom}



\maketitle

\begin{abstract}
We set up a general framework for constructing  linear maximum sum-rank distance (MSRD) codes. We employ the nonassociative algebras $\mathbb{S}_f(K,i_0,\nu,\rho)$ obtained from reducible skew polynomials $f$ with a square-free bound
to construct MSRD codes from their spread sets.

We then generalise these MSRD codes and present two more general linear MSRD code constructions from central skew polynomials. Our constructions generalise and unify the ones presented by Neri and Santonastaso. We present MSRD codes over cyclotomic fields which are not equivalent to the codes of  Neri and Santonastaso, and show that some of their MSRD codes are indeed spread sets of our algebras.
\end{abstract}

\section{Introduction}

Skew polynomial rings
and irreducible skew polynomials
have successfully been used in diverse constructions of both nonassociative division algebras \cite{LS, NewS, PT2} and linear maximum rank distance (MRD) matrix codes, e.g. see \cite{NewS, Sheekey16, Sheekey, Pumpluen2026, PT2, DT2020} and  \cite{LTZ}.
Furthermore, Neri and Santonastaso used  suitable reducible skew polynomials to construct maximum sum-rank distance (MSRD) codes. Neri and Santonastaso's MSRD codes generalise the linearized Reed-Solomon codes \cite{Matr2018}, the twisted linearized Reed-Solomon codes \cite{Neri2022}, and the MRD codes of \cite{Sheekey, PT2}.

General constructions of MSRD and MRD codes
covering broad ranges of parameters are still relatively scarce, however.
The present paper  presents a unified skew polynomial framework for linear  MSRD codes and complements \cite{Pumpluen2026} which looked at a framework but for linear maximum rank distance (MRD) code constructions.
In particular,
the freedom in the choice of the twisting map and the distinguished coefficient we will present gives a lot of flexibility and
provides a useful setting for constructing further examples.

Let $K/F$ be a cyclic Galois field extension of degree $n$ with Galois group  $\Gal (K/F)=\langle\sigma\rangle$ and let $f\in R=K[t;\sigma]$.
 Let $h(t)=\hat h(t^n)\in R$ denote the minimal central left multiple of $f$, so that $\hat h (x)\in F[x]$ is  monic, $x=t^n$ (so that $h$ is a monic bound of $f$). Then the setup employed in \cite{Pumpluen2026} (irreducible $f$)
  automatically implies that $\hat h(x)$ is irreducible in $F[x]$, and that $R/Rh\cong M_k(B)$ is a matrix algebra over some suitable  division ring $B$. This setting yields both division algebras and linear MRD code constructions. For reducible $f\in K[t;\sigma]$, the associative algebra $R/Rh$ becomes a product of matrix algebras.

  In the present paper we will investigate what happens when we construct algebras and linear sum-rank metric codes in the setting we established in \cite{Pumpluen2026} (where $f$ is irreducible, which is the case that $r=1$ in this paper), but where we now use  reducible $f$ with a square-free bound.

 In a slightly different setup, and less general, our approach is already used in \cite{Matr2018, Neri2022, NeriSan2026}  to construct MSRD codes.
Neri and Santonastaso \cite{NeriSan2026} fixed some $\rho\in{\rm Aut}(K)$, some $\nu\in K$, and worked with the general assumption that $h(x)=\hat h_1(x)\cdots\hat h_r(x)$ is a product of pairwise distinct irreducible polynomials  $\hat h_1(x),\dots,\hat h_r(x)\in F[x]$ of the same degree,  such that all $\hat h_j(t^n)$ have the same number $k$ of irreducible factors in $R$.  They constructed linear codes corresponding to the image of the set
$$P_{0,l}=\{d_0+d_1t+\dots+d_{l\mu-1}t^{l\mu-1}+\nu\rho(d_0)t^{l\mu}\,|\, d_i\in K\}$$
 in $R/Rh$,
where $\mu$ is the common degree of the irreducible factors of $h(t)\in R$  \cite[Definition 4.5]{NeriSan2026}. The sum-rank weight of a code element is then determined by its greatest common right divisor with $h$ \cite[Theorems 3.4, 3.8]{NeriSan2026}.
 These codes are linear MSRD codes, whenever $\nu$ satisfies a certain  norm condition \cite[Theorem 4.6]{NeriSan2026}.

Just as in \cite{Pumpluen2026}, we now allow $\rho:K\to K$ to be \emph{any} bijective linear map in this construction. We also allow that the ``twist''  of the skew polynomial $d_0+d_1t+\dots+d_{l\mu-1}t^{l\mu-1}+\nu\rho(d_0)t^{l\mu}$ given by $\dots+\nu\rho(d_0)t^{l\mu}$ can involve other coefficients $d_{i_0}$ and not just $d_0$ when defining the algebras and codes.

Let $F'$ be a field, put $F_0=F\cap F'$ and assume that $F/F_0$ is a field extension of finite degree. We fix an $F'$-linear bijective map $\rho:K\to K$ and some $\nu\in K$.

We choose a monic skew polynomial $f\in R$ of degree $m$, and fix an integer $i_0\in \{0,\dots, m-1\}$.
We first investigate the algebras  $\mathbb{S}_f(K,i_0,\nu,\rho)$ defined on the set $R_m=\{ g\in R\,|\, {\rm deg}(g)<m \}$ and the MSRD codes we get from their spread sets, in Section \ref{sec:reducible}.    For $b(t)=\sum_{i=0}^{m-1} b_it^i$ and $c(t)\in R_m$ the multiplication of $\mathbb{S}_f(K,i_0,\nu,\rho)$ is given by
$$b(t)\circ c(t)= (b(t)+\nu\rho(b_{i_0})t^m )c(t) \text{ mod}_r f,$$
where the right-hand side is the remainder of the product $(b(t)+\nu\rho(b_{i_0})t^m )c(t)$ upon right division by $f$.
This multiplication makes $R_m$ into a nonassociative ring $(R_m,\circ)$, which we denote by $\mathbb{S}_f(K,i_0,\nu,\rho)$. It is an algebra of dimension $m[K:F_0]$ over $F_0$ \cite{Pumpluen2026}.  For irreducible $f$, theses algebras were already studied in \cite{Pumpluen2026}.

 When $f$ is reducible, $\mathbb{S}_f(K,i_0,\nu,\rho)$ is never a division algebra. However, when  the minimal central left multiple of $f$ is a square-free polynomial $h=h_1\cdots h_r$ and we work in the setup as described in Section \ref{sec:squarefree}, we can  describe the minimum distance of our codes which arise as spread sets of the rings $\mathbb{S}=\mathbb{S}_f(K,i_0,\nu,\rho)$ by looking at the kernel of some left multiplication maps (their \emph{left nullity}), see  Section \ref{subsec:nullity}:
 If $f$ has $r_j$ irreducible factors with minimal central left multiple $h_j$, then  left multiplication in $\mathbb{S}_f(K,i_0,\nu,\rho)$ is linear over the eigenring $E(f)\cong \prod_{j=1}^r M_{r_j}(B_j)$ of $f$ \cite{Owen2021}, which is the right nucleus of the Petit algebra $\mathbb{S}_f$ \cite{P66, BPhD},
 and the spread set of the ring $\mathbb{S}_f(K,i_0,\nu,\rho)$  is a sum-rank metric code in $\prod_{j=1}^r M_{k_j}(B_j)$.

  The algebras $\mathbb{S}_f(K,i_0,\nu,\rho)$  and the description of the spread sets of Petit algebras of reducible skew polynomials do not appear in \cite{NeriSan2026}. However, we show that the MSRD codes of \cite[Definition 4.5]{NeriSan2026} with
 $r\leq l<N=rk$ are the spread sets of the algebras $\mathbb{S}_f(K,0,\nu,\rho)$ with $\rho\in{\rm Aut}(K)$, for suitable reducible $f$ (and by Proposition \ref{prop:similar isotopic}, any other $f$ with the same numbers $r_j$ gives an isotopic algebra), and the codes with $\nu=0$ are the spread sets of Petit algebras of reducible skew polynomials. For $r=1$ this applies to the MRD codes of \cite[Section 4]{Pumpluen2026}.

 We generalise  \cite{Pumpluen2026} (where $l=1$) and thus obtain a criterion for our spread sets to be MSRD codes (Theorem \ref{thm:main reducible}).

We then show that the image $\mathcal{C}_{i_0,l}(h)$ of the set
$$P_{i_0,l}=\{d_0+d_1t+\dots+d_{l\mu-1}t^{l\mu-1}+\nu\rho(d_{i_0})t^{l\mu}\,|\, d_i\in K\}$$
in $R/Rh\cong\prod_{j=1}^r M_k(B_j)$ is an MSRD code if and only if
$x\nu^{-1}\rho(x)^{-1}$  is not the $ i_0$th coefficient of a monic right divisor of $ h$  of degree $ l\mu$ for every $ x\in K^\times$
(Theorem \ref{thm:MSRD}). Here, the $B_j$ are division algebras which are uniquely determined by the choice of $h$.

 When $i_0=0$ and $\rho\in{\rm Aut}(K)$, we get the MSRD codes of \cite[Definition 4.5]{NeriSan2026}. We note that our criterion in Theorem \ref{thm:MSRD} is indeed an equivalence, while \cite[Theorem 4.6]{NeriSan2026} gives a sufficient condition.

 For $i_0=0$ and arbitrary $\rho$, we obtain a sufficient norm condition from \cite[Theorem 4.3]{NeriSan2026} (Corollary \ref{cor:norm}) for the codes $\mathcal{C}_{i_0,l}(h)$  to be MSRD codes. For $i_0\not=0$ or $\rho\not\in{\rm Aut}(K)$, the codes $\mathcal{C}_{i_0,l}(h)$ are not covered by \cite{NeriSan2026}.

We compute the left and right idealiser, the centraliser and the center of $\mathcal{C}_{i_0,l}(h)$ for all $i_0$ and all bijective linear maps $\rho$, when $l\mu\geq 3$ and $2l\leq N$ (Theorems \ref{thm:idealisers} and \ref{thm:centraliser}). For $i_0=0$ and $\rho\in{\rm Aut}(K)$ over finite fields, this is \cite[Theorem 5.36]{NeriSan2026}.

In Theorem \ref{thm:norm all i0} we obtain a norm condition for when $\mathcal{C}_{i_0,l}(h)$ is an MSRD code with minimum distance $N-l+1$.
  For $i_0=0$ and $\rho\in{\rm Aut}(K)$ this equivalent condition improves the sufficient condition presented in \cite[Theorem 4.6]{NeriSan2026}.
 We also briefly discuss the case that $n=1$, i.e. $\sigma=id$, which yields MDS codes in the Hamming metric in Section \ref{subsec:MDS}.

In Section \ref{subsec:valued}, we look at MSRD codes over discretely valued fields.
When $F$ is a field with a discrete valuation $v$ whose uniformizer is inert in $K$, and if $h$ has integral coefficients, $v(\nu)>0$ and $\rho$ has ``good reduction'', then we prove that $\mathcal{C}_{i_0,l}(h)$ is an MSRD code for all possible choices of $i_0$ and all $l$ (Theorem \ref{thm:valued}).

We give explicit MSRD codes over $\mathbb{Q}(\zeta_7)$ and $\mathbb{Q}(\zeta_5)$, with $i_0\not=0$, respectively with $\rho$ not an automorphism, which are not equivalent to any of the codes of \cite{NeriSan2026} (Propositions \ref{prop:new codes} and  \ref{prop:new code Q5}).

  Over finite fields, we show that MSRD codes with $i_0\not=0$ exist for $l=N-1$ (Corollary \ref{cor:finite codegree one}), and that the
   code $\mathcal{C}\subset M_2(\mathbb{F}_{11})^3$ of Example \ref{ex:F121} is not equivalent to any of the codes $S_{2,1,2}(\eta,\rho',\mathbf{F}')$ or $D_{2,1,2}(\gamma,\mathbf{F}')$ of \cite[Definitions 4.5 and 4.8]{NeriSan2026}
 (Proposition \ref{prop:new code F121}).

 In Section \ref{subsec:common}, we present a code construction that generalises  both the codes $\mathcal{C}_{i_0,l}(h)$ and the codes $D_{n,s\ell,k}(\gamma,\mathbf{F})$ from \cite[Definition 4.8]{NeriSan2026} and compute the idealisers.

\section{Preliminaries}\label{sec:prelim}

\subsection{Nonassociative algebras} \label{subsec:1}

Let $F$ be a field and let $A$ be an $F$-vector space. $A$ is an \emph{algebra} over $F$ if there exists an $F$-bilinear map $A\times A\to A$, $(x,y) \mapsto x \cdot y$, usually denoted by juxtaposition, the \emph{multiplication} of $A$. An algebra $A$ is \emph{unital} if there is an element in $A$, denoted by 1, such that $1\cdot x=x\cdot 1=x$ for all $x\in A$.
For a nonassociative algebra $A$, the associativity of $A$ is measured by the \emph{associator} $[x, y, z] = (xy) z - x (yz)$. The \emph{left, middle} and \emph{right nucleus} of $A$ are defined as ${\rm Nuc}_l(A) = \{ x \in A \,|\, [x, A, A] = 0 \}$, ${\rm Nuc}_m(A) = \{ x \in A \,|\, [A, x, A] = 0 \}$ and ${\rm Nuc}_r(A) = \{ x \in A \,|\, [A,A, x] = 0 \}$, and are associative subalgebras of $A$.
For $a\in A$, let $L_a$ and $R_a$ denote the left and right multiplication with $a$. A finite-dimensional algebra $A\not=0$ is a \emph{division algebra} if $L_a$ and $R_a$ are bijective for all $0\not=a\in A$, equivalently, if $A$ has no zero divisors. A finite-dimensional division algebra over a finite field is called a \emph{pre-semifield}.

\subsection{Sum-rank metric codes}\label{subsec:sumrank}
Let $B_1,\dots,B_r$ be division algebras, all containing a common field $F_0$ in their centers, let $N=\sum_{j=1}^r k_j$, and define
$$\mathcal{M}=\prod_{j=1}^r M_{k_j}(B_j).$$
  An $F_0$-linear subspace $\mathcal{C}\subset\mathcal{M}$ is called an $F_0$-linear \emph{sum-rank metric code}.  When $r=1$ we obtain rank metric codes.

For $M=(M_1,\dots,M_r)\in\mathcal{C}$, we call
$${\rm wt}(M)=\sum_{j=1}^r {\rm rank}(M_j)$$
the \emph{sum-rank weight} of $M$.
Let $M,M'\in\mathcal{C}$. We call ${\rm wt}(M-M')$
  the \emph{sum-rank distance} of $M$ and $M'$.

The \emph{minimum distance} $d_{\mathcal{C}}$ is the minimum weight of a nonzero element of $\mathcal{C}$.

The Singleton-like bound is well known, see for example \cite[Proposition 34]{Matr2018} or \cite[Theorem 2.2]{NeriSan2026}.

\begin{proposition}[Singleton-like bound]\label{prop:Singleton}
Suppose that $k_1=\dots=k_r=k$ and $[B_1:F_0]=\dots=[B_r:F_0]$.
 Let $\mathcal{C}\subset\mathcal{M}$ be an $F_0$-linear sum-rank metric code with minimum distance $d=d_{\mathcal{C}}$. Then
$${\rm dim}_{F_0}(\mathcal{C})\leq k(N-d+1)[B_1:F_0].$$
\end{proposition}

A code attaining this bound is called a \emph{maximum sum-rank distance (MSRD) code}. When $r=1$, an MSRD codes is a \emph{maximum rank distance}  (MRD) code.

\subsection{Skew polynomial rings}\label{subsec:skewpol}
Let $K/F$ be a cyclic Galois field extension of degree $n$ with ${\rm Gal}(K/F)=\langle\sigma\rangle$. The \emph{skew polynomial ring} $R=K[t;\sigma]$ is the ring of skew polynomials $\{a_0+a_1t+\dots +a_st^s\,|\, a_i\in K\}$, with term-wise addition and multiplication given by the rule $ta=\sigma(a)t$ for all $a\in K$ \cite[Chapter I]{J96}. The skew polynomial ring $R$ has center $C(R) = F[t^n]\cong F[x]$, where $x=t^n$ \cite[Theorem 1.1.22]{J96}. We have ${\rm deg}(fg)={\rm deg}(f)+{\rm deg}(g)$ for all $f,g\in R$.
There exists a right division algorithm in $R$: For all $g,f\in R$, $f\neq 0$, there exist unique $r,q\in R$ such that ${\rm deg}(r)<{\rm deg}(f)$ and $g=qf+r$ \cite[\S1.1]{J96}. For all $g \in R$ let $g \text{ mod}_r f$ denote the remainder of $g$ upon right division by $f$. Every left ideal of $R$ is principal, and for $a,b\in R$ we denote by ${\rm gcrd}(a,b)$ the monic generator of $Ra+Rb$. We have ${\rm deg}({\rm gcrd}(a,b))={\rm dim}_K R/(Ra+Rb)$ \cite[Chapter I]{J96}.

Every nonzero $f\in R$ is \emph{bounded}, that is there exists $f^*\in R$, which is unique up to a scalar in $K^\times$, such that $Rf^*$ is the largest two-sided ideal of $R$ contained in $Rf$. If $t$ does not divide $f$ on the right, we can write $f^*(t)=\hat h(t^n)\in C(R)$ for some monic $\hat h(x)\in F[x]$. Then $f^*$ is also the \emph{minimal central left multiple of} $f$ as defined in \cite{PT2, Sheekey}.

Two skew polynomials $f$ and $g$ are called \emph{similar} if $R/Rf\cong R/Rg$ as left $R$-modules. Every $f\in R$ of positive degree has a factorization into irreducible polynomials, and the irreducible factors in any two such factorizations are, up to order, pairwise similar \cite[Chapter 1]{J96}.

The \emph{eigenring} of some $f\in R$ of degree $m$ is defined as
$$E(f)=\{g\in R_m\,|\, fg\in Rf\},$$
with the multiplication $g\circ g'=gg' \text{ mod}_r f$. The eigenring is an associative algebra, and $E(f)\cong {\rm End}_R(R/Rf)^{op}$ via $g\mapsto (b+Rf\mapsto bg+Rf)$.

\section{Petit algebras}\label{subsec:irreducible}

\subsection{The definition} The set $R_m=\{g\in R\,|\, {\rm deg}(g)<m\}$ endowed with the usual term-wise addition of polynomials and the multiplication $g \circ h = gh \, {\rm mod}_r f$, where the right-hand side is the remainder of dividing the polynomial $gh$ by $f$ from the right, is a unital nonassociative ring we denote by $\mathbb S_f$ or $R/Rf$. We usually will simply use juxtaposition for writing the multiplication in $R/Rf$.
 We call $R/Rf$  a  {\it Petit ring} or a {\it Petit algebra}, since $R/Rf$ is a unital nonassociative algebra over $F$ \cite{P66}.

 For all $a \in K^{\times}$ we have $R/Rf = R/R(af)$, and if $f\in R$ has degree 1 then $R/Rf \cong K$.
In the following, we thus assume that $f$ is monic and that it has degree $m\geq 2$, unless specifically mentioned otherwise.
 A Petit algebra
 $\mathbb{S}_f$ is  associative if and only if $f$ is  two-sided \cite{P66}, i.e. $f$ generates a two-sided ideal in $R$.
 Recall that $f\in R=K[t;\sigma]$ is two-sided in $R$ if and only if $f(t)=g(t)t^s$ for some $g \in C(R)$ and some
integer $s\geq 0$  \cite[Theorem 1.1.22]{J96}.

\begin{theorem}\cite[(1), (2), (5)]{P66}, \cite[Theorem 2.1]{BPhD}\label{thm:Brown}
Let $f\in R$ be of degree $m$.
\\ $(i)$ If $\mathbb{S}_f$ is not associative, then ${\rm Nuc}_l(\mathbb{S}_f)={\rm Nuc}_m(\mathbb{S}_f)=K$ and
$${\rm Nuc}_r(\mathbb{S}_f)=\{g\in R\,|\, {\rm deg}(g)<m \text{ and } fg\in Rf\}=E(f).$$
$(ii)$ The powers of $t$ are associative if and only if $t^m\circ t=t\circ t^m$ if and only if $t\in{\rm Nuc}_r(\mathbb{S}_f)$.
\\ $(iii)$ $\mathbb{S}_f$ is associative if and only if $f$ is right invariant, i.e. if and only if $Rf$ is a two-sided ideal.
\end{theorem}

Let $f\in R$ be monic of degree $m$. We will always assume that $f$ is not divisible by $t$, to avoid pathological cases.

\subsection{When $f$ is irreducible} Let us first consider the case that $f$ is irreducible (and $f(t)\not=t$) \cite{Pumpluen2026}.

Let $h(t)=\hat h(t^n)$ be the minimal central left multiple of $f$. Then $\hat h(x)\in F[x]$ is irreducible, $Rh$ is a maximal two-sided ideal, and $R/Rh$ is a simple algebra with center $E_{\hat h}=F[x]/(\hat h(x))$. Let $k$ be the number of irreducible factors of $h$ in $R$. Let $$B=E(f)={\rm Nuc}_r(\mathbb S_f).$$
  Then $B$ is a central division algebra over $E_{\hat h}$ of degree $s=n/k$, and
$$R/Rh\cong M_k(B),\quad {\rm deg}(h)=km,\quad {\rm deg}(\hat h)=\frac{m}{s}$$
 \cite[Theorem 3]{PT2}. The left $R$-module $R/Rf$ is a right $B$-module of rank $k$, and left multiplication yields an isomorphism
 $$R/Rh\to {\rm End}_B(R/Rf)\cong M_k(B).$$
  For all $a\in R$, the matrix $M_a\in M_k(B)$ representing $b+Rf\mapsto ab+Rf$ with respect to the canonical basis $1,t,t^2\dots t^{m-1}$ satisfies
\begin{equation}\label{eq:rank}
{\rm rank}(M_a)=k-\frac{1}{m}{\rm deg}({\rm gcrd}(a,h))
\end{equation}
(cf. \cite[Theorem 3.13]{NewS} or \cite[Theorem 7]{PT2}). In particular, we know that ${\rm deg}({\rm gcrd}(a,h))$ is a multiple of $m$.

When $F$ is finite then ${\rm deg}(h)=mn$ is maximal, $k=n$, $s=1$ and $B\cong E_{\hat h}\cong \mathbb{F}_{q^m}$ is a field.

All irreducible right divisors of $h$ are similar to $f$, and two irreducible polynomials $f$ and $g$ (both not divisible by $t$) are similar if and only if they have the same minimal central left multiple \cite[Theorem 3.4]{Pum2025}.

\subsection{Our set-up: square-free central polynomials}\label{sec:squarefree}

From now on, unless explicitly stated otherwise, we will use the following notation and assume the following conditions for the skew polynomial $h(t)\in R$ which lies in the center of $R$. When we construct algebras, this $h$ will be the bound of the reducible $f$ in the construction.

\begin{hypothesis}\label{hyp:h}
Let $\hat h_1(x),\dots,\hat h_r(x)\in F[x]$ be pairwise distinct monic irreducible polynomials with $\hat h_j(x)\not=x$. Put $h_j(t)=\hat h_j(t^n)$ and define
$$ \hat h (x)=\hat h_1(x)\cdots\hat h_r(x) \text{ and } h(t)=\hat h(t^n)=h_1 (t)\cdots h_r(t).$$
For each $j\in \{1,\dots,r\}$, we choose an irreducible right divisor $g_j(t)$ of $h_j(t)$ of degree $m_j$. Then $h_j(t)$ is the minimal central left multiple of $g_j(t)$. Then $$B_j=E(g_j)$$
  is a central division algebra over $E_{\hat h_j}=F[x]/(\hat h_j(x))$ of degree $s_j$, and $k_j=n/s_j$, so that
  $$R/Rh_j\cong M_{k_j}(B_j)$$
 and ${\rm deg}(h_j)=k_jm_j$. Put $N=k_1+\dots+k_r$.
\end{hypothesis}

We say that $h(t)$ has \emph{blocks of equal size} if $m_1=\dots=m_r$ and $s_1=\dots=s_r$. In that case we define
 $\mu:=m_1=\dots=m_r$ and $s=s_1=\dots=s_r$. Then $k_1=\dots=k_r=k=n/s$, $N=rk$, ${\rm deg}(h)=N\mu$, and $$[B_j:F_0]=s\mu[F:F_0]$$
  for all  $j\in \{1,\dots,r\}$.

\begin{remark} $(i)$ In the terminology of \cite[Definition 3.1]{NeriSan2026}, $h$ has blocks of equal size if and only if $(\hat h_1,\dots,\hat h_r)$ is a $({\rm deg}(\hat h_1),k)$-\emph{admissible tuple}.
\\ $(ii)$ When $F$ is a finite field, then $h(t)$ has blocks of equal size if and only if all $\hat h_j$ have the same degree $\mu$. In this case, we then have that $k=n$, $N=rn$ and $B_j\cong\mathbb{F}_{q^\mu}$ for all $j\in \{1,\dots,r\}$.
\end{remark}

Let $j\in \{1,\dots,r\}$.
Let $a\in R$, and define left multiplication with $a$ restricted to $R/Rg_j$, which is
a $B_j$-linear map, as
$$L^{(j)}_a: R/Rg_j\to R/Rg_j, \quad L^{(j)}_a(b+Rg_j)= ab+Rg_j.$$
 Let us  fix a basis of the right $B_j$-module $R/Rg_j$ of rank $k_j$. Then let
$$M_a^{(j)}\in M_{k_j}(B_j)$$
be the matrix representing the $B_j$-linear map $L^{(j)}_a$
with respect to this basis.  Note that the matrix $M_a^{(j)}$  only depends on the choice of $a+Rh_j$.  That is, the isomorphism
$$R/Rh_j\cong M_{k_j}(B_j)$$
is given by $$a+Rh_j\mapsto M_a^{(j)}.$$

\begin{lemma}\label{le:CRT}
Assume Hypothesis \ref{hyp:h}.
\\  $(i)$ \cite[Theorem 53]{Owen2021} The canonical map
$$\Psi: R/Rh\to\prod_{j=1}^r R/Rh_j\cong \prod_{j=1}^r M_{k_j}(B_j),\quad a(t)+Rh\mapsto (M_a^{(1)},\dots,M_a^{(r)}),$$
is an isomorphism of algebras over $F$. In particular, $R/Rh$ is semisimple.
\\ $(ii)$ For all $a(t)\in R$ we have
$${\rm deg}({\rm gcrd}(a(t),h(t)))=\sum_{j=1}^r{\rm deg}({\rm gcrd}(a(t),h_j(t))).$$
$(iii)$  For all $a(t)\in R$ and all $j\in \{1,\dots,r\}$, we have
$${\rm rank}(M_a^{(j)})=k_j-\frac{1}{m_j}{\rm deg}({\rm gcrd}(a(t),h_j(t))).$$

\end{lemma}

\begin{proof}
 $(ii) $ The map $ \Psi: R/Rh\to\prod_{j=1}^r R/Rh_j\cong \prod_{j=1}^r M_{k_j}(B_j)$ from $(i)$ maps every left ideal  $R/Rh$ to a left ideal of
$\prod_{j=1}^r M_{k_j}(B_j)$ which is a product of left ideals  $(Ra+Rh_j)/Rh_j$; we get
  $$R/(Ra+Rh) \cong \prod_{j=1}^r R/(Ra+Rh_j).$$
   Since ${\rm deg}({\rm gcrd}(a,b))={\rm dim}_K R/(Ra+Rb)$ for all $a,b\in R$, comparing dimensions of these left $R$-modules over $K$ yields the assertion.
\\ $(iii)$ The assertion follows from (\ref{eq:rank}) applied to $g_j(t)$ and $h_j(t)$.
\end{proof}

As a direct consequence from  Lemma \ref{le:CRT}$(ii)$ and $(iii)$ we can compute the sum-rank weight for the image of $a+Rh$ in $\prod_{j=1}^r M_{k_j}(B_j)$:

\begin{corollary}\label{cor:weight}
Assume Hypothesis \ref{hyp:h} and that $m_1=\dots=m_r=\mu$. Let $a(t)\in R$. Then the sum-rank weight of the image of $a(t)+Rh$ in $\prod_{j=1}^r M_{k_j}(B_j)$ is
$${\rm wt}(a(t)+Rh)=N-\frac{1}{\mu}{\rm deg}({\rm gcrd}(a(t),h(t))).$$
\end{corollary}

\begin{proof}
By  Lemma \ref{le:CRT}$(iii)$, we have
$${\rm wt}(a(t)+Rh)=\sum_{j=1}^r{\rm rank}(M_a^{(j)})=\sum_{j=1}^r\Big(k_j-\frac{1}{\mu}{\rm deg}({\rm gcrd}(a(t),h_j(t)))\Big),$$
since $m_j=\mu$ for all $j$. As $N=k_1+\dots+k_r$, and ${\rm deg}({\rm gcrd}(a(t),h(t)))=\sum_{j=1}^r{\rm deg}({\rm gcrd}(a(t),h_j(t)))$ by Lemma \ref{le:CRT}$(ii)$, the right-hand side equals $N-\frac{1}{\mu}{\rm deg}({\rm gcrd}(a(t),h(t)))$.
\end{proof}

Note that Lemma \ref{le:CRT}$(ii)$, $(iii)$ and Corollary \ref{cor:weight} are \cite[Theorems 3.4 and 3.8]{NeriSan2026}, formulated in our notation. There they are stated only for admissible tuples. Note that we do not assume all blocks must have equal size.
 We included the proofs for the convenience of the reader.

\subsection{The right nucleus of $\mathbb{S}_f$ when $h$ is square-free}

 We already know that ${\rm Nuc}_r(\mathbb{S}_f)=E(f)$ and will now break this down into a direct sum.
We will assume the following.

\begin{hypothesis}\label{hyp:f}
Let $f\in R$ be monic of degree $m$ and not divisible by $t$. Suppose that $f$ has minimal central left multiple $h=h_1\cdots h_r$ satisfying Hypothesis \ref{hyp:h}. For each $j$, let $r_j$ be the number of irreducible factors of $f$ which have minimal central left multiple $h_j$
 in any given factorization of $f$ into irreducible polynomials.
Put $l=r_1+\dots+r_r$.
\end{hypothesis}

The irreducible factors of $f$ with minimal central left multiple $h_j$ are exactly those which are similar to $g_j$ (e.g., see \cite[Theorem 3.4]{Pum2025}). Since a decomposition into irreducible skew polynomials is unique up to order and similarity \cite{J96},  $r_j$ is uniquely determined, and $m=r_1m_1+\dots+r_rm_r$.

 When $l=r$ then $f$ has a decomposition $f=f_1f_2\cdots f_r$ into irreducible polynomials $f_1,\dots,f_r$ which are pairwise not similar, and $h_j$ is the minimal central left multiple of $f_j$ (here, $g_j=f_j$).

\begin{corollary}\label{cor:nucleus reducible} \cite[Theorem 53]{Owen2021}
Assume Hypothesis \ref{hyp:f}. If $\mathbb{S}_f$ is not associative, then
$${\rm Nuc}_r(\mathbb{S}_f)=E(f)\cong \prod_{j=1}^r M_{r_j}(B_j).$$
\\
In particular, when  $F=\mathbb F_q$ is finite then
$${\rm Nuc}_r(\mathbb{S}_f)\cong \prod_{j=1}^r M_{r_j}(\mathbb{F}_{q^{m_j}})$$
 and ${\rm Nuc}_r(\mathbb{S}_f)$ is commutative if and only if $l=r$.
\end{corollary}

\begin{proposition}\label{prop:structure}
Assume Hypothesis \ref{hyp:f}.
\\ $(i)$ Let $f=f_1f_2\cdots f_r$ with irreducible polynomials $f_1,\dots,f_r$ which are pairwise not similar, and let $h_j$ be the minimal central left multiple of $f_j$. Then $h=h_1\cdots h_r$ is the minimal central left multiple of $f$.
\\ $(ii)$ \cite[Theorem 53$(v)$]{Owen2021} Let $(R/Rg_j)^{r_j}$ denote the direct sum of $r_j$ copies of $R/Rg_j$. Then $R/Rf$ is a semisimple left $R$-module, and
$$R/Rf\cong \bigoplus_{j=1}^r (R/Rg_j)^{r_j}$$
as left $R$-modules, with $r_j\geq 1$ for all $j\in \{1,\dots,r\}$.
\\ $(iii)$ \cite[Theorem 53$(vi)$]{Owen2021} We have
 $$E(f)\cong \prod_{j=1}^r M_{r_j}(B_j).$$
  In particular,  $E(f)$ is commutative if and only if $l=r$ and all $B_j$ are commutative (e.g., if $F$ is finite and $l=r$).
\\ $(iv)$ The map
$$L_a: R/Rh\to{\rm End}_{E(f)}(R/Rf),\quad a+Rh\mapsto (b+Rf\mapsto ab+Rf),$$
is an isomorphism of $F$-algebras. Under this isomorphism, $a+Rh$ acts on each copy of $R/Rg_j$ in $(ii)$ by the matrix $M^{(j)}_a\in M_{k_j}(B_j)$ of Lemma \ref{le:CRT}$(iii)$. In particular, we have
$${\rm End}_{E(f)}(R/Rf)\cong\prod_{j=1}^r M_{k_j}(B_j).$$
\end{proposition}

It remains to prove $(i)$ and $(iv)$.
\begin{proof}
$(i)$ For $r=1$ the assertion holds by definition of $h_1$. We now use induction on $r$.

Let $r\geq 2$, $f'=f_1\cdots f_{r-1}$ and $h'=h_1\cdots h_{r-1}$. By the induction hypothesis, we know that $h'=af'$ for some $a\in R$, and $h_r=bf_r$ for some $b\in R$. Since $h'$ is central, we have
$$h=h'h_r=h'bf_r=bh'f_r=baf'f_r=baf\in Rf.$$

Conversely, let $c\in Rf$ be central, and let $1\leq i\leq r$.
We have $c\in Rf\subset Rf_i\cdots f_r$. The map
$$R/Rf_i\to Rf_{i+1}\cdots f_r/Rf_i\cdots f_r,\quad b+Rf_i\mapsto bf_{i+1}\cdots f_r+Rf_i\cdots f_r,$$
is an isomorphism of left $R$-modules (for $i=r$, we assume $f_{i+1}\cdots f_r=1$). For every $x\in Rf_{i+1}\cdots f_r$ we have $cx=xc\in Rc\subset Rf_i\cdots f_r$, as $c$ is central. So $c$ annihilates the module $Rf_{i+1}\cdots f_r/Rf_i\cdots f_r$, and hence also $R/Rf_i$. In particular $c=c\cdot 1\in Rf_i$, i.e. $c$ is a central left multiple of $f_i$. Thus $c\in Rh_i$, since $h_i$ is the minimal central left multiple of $f_i$.
Since the polynomials $\hat h_1,\dots,\hat h_r$ are pairwise coprime in $F[x]$, we conclude that $c\in Rh$.
\\ $(iv)$ Since $Rfz\subset Rf$ for all $z\in E(f)$, left multiplication with $a\in R$ commutes with the right action of $E(f)$,  and $Rh\subset Rf$ annihilates $R/Rf$, since $h$ is central. Therefore the map $L_a: R/Rh\to{\rm End}_{E(f)}(R/Rf),$ $ a+Rh\mapsto (b+Rf\mapsto ab+Rf),$ is a well defined homomorphism of $F$-algebras. If $a+Rh$ is mapped to zero, then $aR\subset Rf$, so $RaR$ is a two-sided ideal contained in $Rf$, hence contained in $Rh$, and $a\in Rh$.

 Moreover, $h_i$ annihilates every copy of $R/Rg_i$, since $h_i$ is central and lies in $Rg_i$. Hence the factor $R/Rh_j$ of $R/Rh\cong\prod_{i}R/Rh_i$ acts as zero on the copies of $R/Rg_i$ for all $i\not=j$. Furthermore on each copy of $R/Rg_j$, $R/Rh_j$  acts via the isomorphism $R/Rh_j\cong{\rm End}_{B_j}(R/Rg_j)$ of Section \ref{subsec:irreducible}, i.e. $a+Rh$ acts by $M^{(j)}_a$.

It remains to show that every $E(f)$-linear endomorphism $\varphi$ of $R/Rf$ is of this form. Since $E(f)\cong{\rm End}_R(R/Rf)^{op}$, $\varphi$ commutes with all $R$-linear endomorphisms of $R/Rf$, in particular with the projections onto the copies of $R/Rg_j$ in $(ii)$ and with the maps which exchange two copies of $R/Rg_j$. Hence $\varphi$ maps each copy of $R/Rg_j$ into itself and acts on all copies of $R/Rg_j$ by the same map $\varphi_j$. Since $\varphi$ also commutes with $B_j=E(g_j)$, acting on each copy of $R/Rg_j$, the map $\varphi_j$ is $B_j$-linear, so $\varphi_j$ is given by an element of $R/Rh_j\cong{\rm End}_{B_j}(R/Rg_j)$.
\end{proof}

\begin{remark}\label{rem:existence f} Fix some integers $r_1,\dots,r_r$ with $1\leq r_j\leq k_j$. Then we can construct a skew polynomial $f\in R$ satisfying Hypothesis \ref{hyp:f} for these fixed $r_j$: let us first observe that $R/Rh_j\cong M_{k_j}(B_j)$ is the sum of $k_j$ copies of $R/Rg_j$. Take the sum of $k_j-r_j$ of these copies and view this as $Rs_j/Rh_j$ for a monic right divisor $s_j$ of $h_j$, so that we get $R/Rs_j\cong (R/Rg_j)^{r_j}$.

Then let $f$ be the monic generator of $Rs_1\cap\dots\cap Rs_r$. Since the two-sided ideals $Rh_j$ are pairwise co-maximal, the Chinese Remainder Theorem yields that $$R/Rf\cong\bigoplus_{j=1}^rR/Rs_j\cong\bigoplus_{j=1}^r(R/Rg_j)^{r_j}.$$
 Thus $f$ has degree $\sum_jr_jm_j$ and minimal central left multiple $h$.
\end{remark}

\section{The algebras $\mathbb{S}_f(K,i_0,\nu,\rho)$}\label{sec:reducible}

Choose a monic $f\in R=K[t;\sigma]$  of degree $m$. We use the same setup as in \cite{Pumpluen2026}: we choose an integer $i_0\in \{0,\dots, m-1\}$, some $\nu\in K$, an $F'$-linear bijective $\rho:K\to K$, $F_0=F\cap F'$ and suppose throughout  that $F/F_0$ is a field extension of finite degree.

Let $b(t), c(t)\in R_m$ with  $b(t)=\sum_{i=0}^{m-1} b_it^i $. The multiplication defined on $R_m$ via
$$b(t)\circ c(t)= (b(t)+\nu\rho(b_{i_0})t^m )c(t)\,\,{\rm mod}_r f,$$
where the right hand side is the remainder of dividing $(b(t)+\nu\rho(b_{i_0})t^m )c(t)$ by $f$ on the right,
makes the set $R_m$ into a non-unital nonassociative ring $(R_m,\circ)$ (with the usual polynomial addition),
which we denote by  $\mathbb{S}_f(K,i_0,\nu,\rho)$.  This nonassociative ring  $\mathbb{S}_f(K,i_0,\nu,\rho)$ is an algebra over $F_0$
and when viewed as $F_0$-vector space, we know that
$${\rm dim}_{F_0} \mathbb{S}_f(K,i_0,\nu,\rho)=m[K:F_0].$$

If we take  the skew polynomial appearing on the right-hand side of the equation and write $(b(t)+\nu\rho(b_{i_0})t^m )c(t)=qf+r$ for uniquely determined $q,r\in R$ with ${\rm deg}(r)<{\rm deg}(f)$ using right
division by $f$, then we can rewrite the multiplication of $\mathbb{S}_f(K,i_0,\nu,\rho)$ as
  $$b(t)\circ c(t)= (b(t)+\nu\rho(b_{i_0})t^m )c(t)-qf.$$
The unital  algebra $\mathbb{S}_f= \mathbb{S}_f(K,i_0,0,\rho)$ thus has multiplication
$b(t)\circ c(t)=b(t) c(t)\,\,{\rm mod}_r f$ and is  a Petit algebra.

\begin{proposition}\label{prop:similar isotopic}
 If $f,g\in R$ are similar monic polynomials of degree $m$  then the rings  $\mathbb{S}_g(K,i_0,\nu,\rho)$ and $\mathbb{S}_f(K,i_0,\nu,\rho)$ are isotopic.
\end{proposition}

\begin{proof}
  If $f,g\in R$ are similar monic polynomials of degree $m$  then there exists an isomorphism  $\Phi:R/Rg\rightarrow R/Rf$, $\Phi(1+Rg)=u+Rf$ with $u\in R_m$, of left $R$-modules. We can define $H:R_m\rightarrow R_m$, $H(w)=wu \text{ mod}_r f$. Then
 we have
$$H(w\circ_g z)=w\circ_f H(z)\quad\text{for all } w,z\in R_m,$$
where $\circ_g$ and $\circ_f$ denote the multiplications of $\mathbb{S}_g(K,i_0,\nu,\rho)$ and $\mathbb{S}_f(K,i_0,\nu,\rho)$.

Identify $R_m$ with $R/Rg$ and with $R/Rf$. Then $H(w)=\Phi(w+Rg)$, since $\Phi(w+Rg)=w\Phi(1+Rg)=wu+Rf$. So $H$ is bijective and left $K$-linear. Both multiplications are given by $w\circ z=w'z$ modulo the respective polynomial, with $w'=w+\nu\rho(w_{i_0})t^m$ the same element of $R$ in both cases, as ${\rm deg}(f)={\rm deg}(g)=m$. Since $\Phi$ is $R$-linear,
$H(w\circ_g z)=\Phi(w'z+Rg)=w'\Phi(z+Rg)=w'H(z)+Rf=w\circ_f H(z).$
\end{proof}

This generalizes \cite[Theorem 3.4]{Pum2025} which was only proved for Petit algebras (where $\nu=0$).

\subsection{The left nullity for $\mathbb{S}_f(K,i_0,\nu,\rho)$} \label{subsec:nullity}
We want to describe the minimum distance of our codes which arise as spread sets of our algebras $\mathbb{S}=\mathbb{S}_f(K,i_0,\nu,\rho)$.

We assume Hypothesis \ref{hyp:f}.

For $a=\sum_{i=0}^{m-1}a_it^i\in R_m$ put
$$a'=a+\nu\rho(a_{i_0})t^m\in R,$$
so that $a\circ b=a'b \text{ mod}_r f$ for all $b\in R_m$. Hence the left multiplication $L_a:\mathbb{S}\to \mathbb{S}$  is exactly the left multiplication with $a'+Rh$ on $R/Rf$. By Proposition \ref{prop:structure}$(iv)$, $L_a$ is right $E(f)$-linear, and it acts on each copy of $R/Rg_j$ by the matrix $M^{(j)}_{a'}\in M_{k_j}(B_j)$.

The spread set
$$\mathcal{C}(\mathbb{S})=\{L_a\,|\, a\in\mathbb{S}\}\subset {\rm End}_{E(f)}(R/Rf)\cong\prod_{j=1}^r M_{k_j}(B_j),\quad L_a\mapsto (M^{(1)}_{a'},\dots,M^{(r)}_{a'}),$$
is an $F_0$-linear sum-rank metric code.

We call
$${\rm null}_l(a)=\sum_{j=1}^r {\rm dim}_{B_j}{\rm ker}(M^{(j)}_{a'})$$
the \emph{left nullity} of $a$. For $l=r$, ${\rm dim}_{B_j}{\rm ker}(M^{(j)}_{a'})$ is the dimension of the kernel of $L_a$ restricted to the summand $R/Rg_j$ of $R/Rf$.

Let $c\geq 0$ be an integer. The ring  $\mathbb{S}_f(K,i_0,\nu,\rho)$ has \emph{left nullity at most $c$} if ${\rm null}_l(a)\leq c$ for all $0\not=a\in \mathbb{S}_f(K,i_0,\nu,\rho)$.

Thus $\mathbb{S}_f(K,i_0,\nu,\rho)$ has left nullity at most $0$ if and only if all left multiplications $L_a$ with $a\not=0$ are injective, i.e. if and only if $\mathbb{S}_f(K,i_0,\nu,\rho)$ has no zero divisors.

The sum-rank weight of $L_a$ determines the left nullity of $a$ and vice versa:
\begin{lemma}\label{le:weightnullity}
We have
$${\rm wt}(L_a)+{\rm null}_l(a)=N\quad\text{for all } a\in\mathbb{S}.$$
 In particular, the minimum distance of $\mathcal{C}(\mathbb{S})$ is $$N-\max\{{\rm null}_l(a)\,|\, 0\not=a\in\mathbb{S}\}.$$
\end{lemma}

\begin{proof}
 Since $M^{(j)}_{a'}$ is a $k_j\times k_j$ matrix over $B_j$, the Rank-Nullity Theorem gives
$${\rm rank}(M^{(j)}_{a'})+{\rm dim}_{B_j}{\rm ker}(M^{(j)}_{a'})=k_j$$
for each $j$. Summing over $j$, we obtain the first assertion. The second one follows immediately.
\end{proof}

\begin{lemma}\label{le:main reducible}
Assume Hypothesis \ref{hyp:f} and that $m_1=\dots=m_r=\mu$, so that $m=l\mu$. Let $\mathbb{S}=\mathbb{S}_f(K,i_0,\nu,\rho)$.
\\ $(i)$ For all $0\not=a\in\mathbb{S}$ we have
$${\rm null}_l(a)=\frac{1}{\mu}{\rm deg}({\rm gcrd}(a',h))\leq l.$$
Moreover, ${\rm null}_l(a)=l$ if and only if $a'$ is a right divisor of $h$ of degree $m$.
\\ $(ii)$ Suppose that $h$ has blocks of equal size $k$ and that $l<N$. Then the $F_0$-linear map
$$\Gamma:\mathbb{S}\to{\rm End}_{E(f)}(R/Rf),\quad a\mapsto L_a,$$
is injective, and ${\rm dim}_{F_0}(\mathcal{C}(\mathbb{S}))=lk[B:F_0]$.
\\ $(iii)$ Suppose that $h$ has blocks of equal size $k$ and that $2\leq l<N$. Then $\mathbb{S}$ has zero divisors.
\end{lemma}

\begin{proof}
$(i)$ By Lemma \ref{le:weightnullity} and Corollary \ref{cor:weight}, we have
$${\rm null}_l(a)=N-{\rm wt}(a'+Rh)={\rm deg}({\rm gcrd}(a',h))/\mu.$$
 Since $a\not=0$, also $a'\not=0$ and ${\rm deg}({\rm gcrd}(a',h))\leq{\rm deg}(a')\leq m=l\mu$. Equality holds if and only if ${\rm gcrd}(a',h)$ is $a'$ up to a scalar and ${\rm deg}(a')=m$, i.e. if and only if $a'$ is a right divisor of $h$ of degree $m$.
\\ $(ii)$ Let $a\in\mathbb{S}$ with $L_a=0$ then  $a'\in Rh$ (Proposition \ref{prop:structure}$(iv)$).
 But ${\rm deg}(a')\leq m=l\mu<N\mu={\rm deg}(h)$, as $l<N$, so $a'=0$, and hence $a=0$. Since $\mathcal{C}(\mathbb{S})=\Gamma(\mathbb{S})$, we obtain
$${\rm dim}_{F_0}(\mathcal{C}(\mathbb{S}))={\rm dim}_{F_0}(\mathbb{S})=l\mu[K:F_0]=l\mu n[F:F_0]=lk\cdot s\mu[F:F_0]=lk[B:F_0].$$
\\ $(iii)$ Suppose that $L_a$ is injective for every $0\not=a\in \mathbb S$. Then ${\rm null}_l(a)=0$ for all $0\not=a\in\mathbb{S}$, so $\mathcal{C}(\mathbb{S})$ has minimum distance $N$ by Lemma \ref{le:weightnullity}. By $(ii)$ and Proposition \ref{prop:Singleton}, we obtain $lk[B:F_0]\leq k[B:F_0]$, a contradiction since $l\geq 2$. Hence there exists $a\not=0$ such that $L_a$ is not injective, and thus $\mathbb{S}$ has zero divisors.
\end{proof}

Define
$$P_{i_0}=\{d_0+d_1t+\dots+d_{m-1}t^{m-1}+\nu\rho(d_{i_0})t^m\,|\, d_i\in K\}=\{a'\,|\, a\in R_m\},$$
 and let
 $$D_{i_0}(h)=\{ s_{i_0}\,|\,  s_{i_0}\not=0 \text{ and } s(t)=s_0+s_1t+\dots+s_{i_0}t^{i_0}+\dots +t^{m} \text{ is a monic right divisor of } h\}.$$

\begin{proposition}\label{prop:main reducible}
Assume Hypothesis \ref{hyp:f} and that $m_1=\dots=m_r=\mu$, so that $m=l\mu$. Let $\mathbb{S}=\mathbb{S}_f(K,i_0,\nu,\rho)$.
\\ $(i)$
$\mathbb{S}$ has left nullity at most $l-1$ if and only if $P_{i_0}$ contains no right divisor of $h$ of degree $m$. For $\nu\in K^\times$ this is equivalent to
$$x\nu^{-1}\rho(x)^{-1}\not\in D_{i_0}(h)$$
for all $ x\in K^\times$.
\\
$(ii)$ The Petit algebra $\mathbb{S}_f=\mathbb{S}_f(K,i_0,0,\rho)$ has left nullity at most $l-1$.
\end{proposition}

\begin{proof}
$(i)$ The first equivalence follows from Lemma \ref{le:main reducible}$(i)$, since $\{a'\,|\, 0\not=a\in R_m\}=P_{i_0}\setminus\{0\}$. Every right divisor of $h$ of degree $m$ is of the form $cs$ with $c\in K^\times$ and $s$ a monic right divisor of $h$ of degree $m$. The polynomial $cs$ has leading coefficient $c$ and $i_0$th coefficient $cs_{i_0}$, so $cs\in P_{i_0}$ if and only if $c=\nu\rho(cs_{i_0})$. If this holds with $c\not=0$, then $s_{i_0}\not=0$ and $x=cs_{i_0}\in K^\times$ satisfies $c=\nu\rho(x)$, i.e. $s_{i_0}=x/(\nu\rho(x))$.

Conversely, if $s_{i_0}=x/(\nu\rho(x))$ for some $x\in K^\times$, then $c=\nu\rho(x)\in K^\times$ satisfies $cs_{i_0}=x$ and $c=\nu\rho(cs_{i_0})$.
\\ $(ii)$ For $\nu=0$, every element of $P_{i_0}$ has degree less than $m$, so it is not a right divisor of $h$ of degree $m$. Now apply $(i)$.
\end{proof}

\begin{theorem}\label{thm:main reducible}
Assume Hypothesis \ref{hyp:f} and that $m_1=\dots=m_r=\mu$, so that $m=l\mu$. Suppose that $h$ has blocks of equal size $k$, let $N=rk$, and suppose that $l<N$, i.e. $f$ is not two-sided. Let $\nu\in K^\times$ and $\mathbb{S}=\mathbb{S}_f(K,i_0,\nu,\rho)$. Then the spread set $\mathcal{C}(\mathbb{S})$ of $\mathbb{S}$ is an MSRD code with minimum sum-rank distance $N-l+1$ if and only if for all $x\in K^\times$, $x\nu^{-1}\rho(x)^{-1}$ is not the $i_0$th coefficient of a monic right divisor of $h$ of degree $l\mu$.
\end{theorem}

\begin{proof}
By Lemma \ref{le:weightnullity}, the minimum distance of $\mathcal{C}(\mathbb{S})$ is $d=N-\max\{{\rm null}_l(a)\,|\, 0\not=a\in\mathbb{S}\}$. By Lemma \ref{le:main reducible}$(i)$, we have ${\rm null}_l(a)\leq l$ for all $0\not=a\in\mathbb{S}$, so $d\geq N-l$. On the other hand, ${\rm dim}_{F_0}(\mathcal{C}(\mathbb{S}))=lk[B:F_0]$ by Lemma \ref{le:main reducible}$(ii)$, and Proposition \ref{prop:Singleton} yields $lk\leq k(N-d+1)$, i.e. $d\leq N-l+1$.

Hence $\mathcal{C}(\mathbb{S})$ is an MSRD code with minimum distance $N-l+1$ if and only if ${\rm null}_l(a)\leq l-1$ for all $0\not=a\in\mathbb{S}$, i.e. if and only if $\mathbb{S}$ has left nullity at most $l-1$. Since $m=l\mu$, by Proposition \ref{prop:main reducible}$(i)$ this holds if and only if $x\nu^{-1}\rho(x)^{-1}\not\in D_{i_0}(h)$ for all $x\in K^\times$. As $x\nu^{-1}\rho(x)^{-1}\not=0$, this is the assertion.
\end{proof}

 Note that when $l=1$, then $f$ is irreducible and Theorem \ref{thm:main reducible} is the criterion of \cite{Pumpluen2026} for $\mathbb{S}_f(K,i_0,\nu,\rho)$ to be a division algebra. Moreover, then  Proposition \ref{prop:main reducible}$(ii)$ is the well-known fact that $\mathbb{S}_f$ is a division algebra when $f$ is irreducible.

\begin{remark}
$(i)$ Proposition \ref{prop:main reducible}$(ii)$ is a sum-rank analogue of the fact that Petit algebras of irreducible polynomials are division algebras: the Petit algebra of a reducible $f$ as in Hypothesis \ref{hyp:f} is ``as close to a division algebra as possible''.
\\ $(ii)$ If $l=N$, then $f=h$ is two-sided and $\mathbb{S}_f=R/Rh$ is associative; this case is excluded in Lemma \ref{le:main reducible}$(ii)$, $(iii)$ and in Theorem \ref{thm:main reducible}.
\end{remark}

\section{MSRD codes from square-free central polynomials}\label{sec:codes}

\subsection{ The linear codes $\mathcal{C}_{i_0,l}(h)$} Assume Hypothesis \ref{hyp:h} and that $h$ has blocks of equal size, with $m_j=\mu$, $k_j=k\geq 2$ and $N=rk$.

The general construction of linear MSRD and MRD codes presented here and in \cite[Section 4]{Pumpluen2026} (where $f$ is irreducible with minimal central left multiple $h=h_1$), only depends on the central polynomial $h$, and not on $f$.
 We therefore can simply work with such a square-free central polynomial $h=h_1h_2\cdots h_r$  satisfying Hypothesis \ref{hyp:h}.

Let $1\leq l<N$, $i_0\in\{0,\dots,l\mu-1\}$, $\nu\in K$, and $\rho:K\to K$ a bijective $F'$-linear map. Define the set
$$P_{i_0,l}=\{d_0+d_1t+\dots+d_{l\mu-1}t^{l\mu-1}+\nu\rho(d_{i_0})t^{l\mu}\,|\, d_i\in K\},$$
and let $\mathcal{C}_{i_0,l}(h)$ be the image of $P_{i_0,l}$ in
$$R/Rh\cong \prod_{j=1}^r M_k(B_j).$$

 \begin{remark}  So how does this code construction relate to the algebras $\mathbb{S}_f(K,i_0,\nu,\rho)$ and their spread sets?

  For $r\leq l<N$ the code $\mathcal{C}_{i_0,l}(h)$ is the spread set of the algebra $\mathbb{S}_f(K,i_0,\nu,\rho)$ for any $f$ satisfying Hypothesis \ref{hyp:f} with $r_1+\dots+r_r=l$, and such $f$ exist by Remark \ref{rem:existence f}. Thus the algebras of Section \ref{sec:reducible} produce all the codes $\mathcal{C}_{i_0,l}(h)$ with $r\leq l<N$ as spread sets.
Indeed, for such $f$ we have ${\rm deg}(f)=l\mu$, so $P_{i_0}=P_{i_0,l}$, and the spread set of $\mathbb{S}_f(K,i_0,\nu,\rho)$ is $\mathcal{C}_{i_0,l}(h)$ by Proposition \ref{prop:structure}$(iv)$. In this case, Theorem \ref{thm:MSRD} becomes Theorem \ref{thm:main reducible}.

 In particular, for $r=1$, i.e. $h=h_1$, and $l=1$, the linear code $\mathcal{C}_{i_0,1}(h_1)$ is the spread set of the algebra $\mathbb{S}_f(K,i_0,\nu,\rho)$ for any irreducible $f$ with minimal central left multiple $h=h_1$, cf. \cite{Pumpluen2026}, and  $\mathcal{C}_{i_0,1}(h_1)$ is an MRD code if and only if $\mathbb{S}_f(K,i_0,\nu,\rho)$ is a division algebra.

 And how does this code construction relate to the division algebras $\mathbb{S}_f(K,i_0,\nu,\rho)$ from \cite{Pumpluen2026} and their spread sets?
 If $f$ is irreducible with minimal central left multiple $h_1$, then the spread set of $\mathbb{S}_f(K,i_0,\nu,\rho)$, a rank-metric code in $M_k(B_1)$, is the projection of the code $\mathcal{C}_{i_0,1}(h)$ onto the first factor $M_k(B_1)$, the one belonging to the minimal central left multiple $h_1$ of $f$. Thus for irreducible $f$, the $F_0$-algebra $\mathbb{S}_f(K,i_0,\nu,\rho)$ only ``sees'' one block.

  For $1\leq l<r$, the code $\mathcal{C}_{i_0,l}(h)$ cannot be the spread set of some algebra $\mathbb{S}_f(K,i_0,\nu,\rho)$: such an algebra with spread set in $\prod_{j=1}^rM_k(B_j)$ requires $f$ to have minimal central left multiple $h$, hence ${\rm deg}(f)=l\mu$ with $l\geq r$.
\end{remark}

Let
$$D_{l,i_0}(h)=\{ s_{i_0}\,|\,  s_{i_0}\not=0 \text{ and } s(t)=s_0+s_1t+\dots+s_{i_0}t^{i_0}+\dots +t^{l\mu} \text{ a monic right divisor of } h \}$$
 be the  \emph{set of all the nonzero $i_0$th coefficients of monic skew polynomials that are right divisors of $h$ of degree $l\mu$}.

 We can now generalise \cite[Theorems 4.1 and 4.2$(i)$]{Pumpluen2026}, which are the case  $r=1$ in the following result.

\begin{theorem}\label{thm:MSRD}
$(i)$ $\mathcal{C}_{i_0,l}(h)$ is an $F_0$-linear sum-rank metric code of dimension
$${\rm dim}_{F_0}(\mathcal{C}_{i_0,l}(h))=l\mu[K:F_0]=lk[B:F_0].$$
$(ii)$ $\mathcal{C}_{i_0,l}(h)$ is an MSRD code with minimum distance $N-l+1$, if and only if $P_{i_0,l}$ contains no right divisor of $h$ of degree $l\mu$. For $\nu\in K^\times$, this is equivalent to
$$x\nu^{-1}\rho(x)^{-1}\not\in D_{l,i_0}(h)\quad\text{for all } x\in K^\times.$$
$(iii)$ For $\nu=0$, $\mathcal{C}_{i_0,l}(h)$ is an MSRD code with minimum distance $N-l+1$.
\end{theorem}

\begin{proof}
$(i)$ The code $\mathcal{C}_{i_0,l}(h)$ is the image of the $F_0$-linear map
$$\Phi: K^{l\mu}\to R/Rh,\quad (d_0,\dots,d_{l\mu-1})\mapsto d_0+d_1t+\dots+d_{l\mu-1}t^{l\mu-1}+\nu\rho(d_{i_0})t^{l\mu}+Rh.$$
The map $\Phi$ is injective, since every skew polynomial $d_0+d_1t+\dots+d_{l\mu-1}t^{l\mu-1}+\nu\rho(d_{i_0})t^{l\mu}+Rh$ in the image of $\Phi$ has degree at most $l\mu<N\mu={\rm deg}(h)$, so it can lie in $Rh$ only when it is the zero polynomial. Hence
$${\rm dim}_{F_0}(\mathcal{C}_{i_0,l}(h))=l\mu[K:F_0]=l\mu n[F:F_0]$$
 and $lk[B:F_0]=l\cdot\frac{n}{s}\cdot s\mu[F:F_0]$.
\\ $(ii)$ Let $0\not=g\in P_{i_0,l}$. By Corollary \ref{cor:weight}, we have
$${\rm wt}(g+Rh)=N-{\rm deg}({\rm gcrd}(g,h))/\mu.$$
 Since ${\rm deg}({\rm gcrd}(g,h))\leq{\rm deg}(g)\leq l\mu$, we get
 $${\rm wt}(g+Rh)\geq N-l.$$
  The equality ${\rm wt}(g+Rh)= N-l$ holds, if and only if $g$ is a right divisor of $h$ of degree $l\mu$. By Proposition \ref{prop:Singleton} and $(i)$, the minimum distance $d$ satisfies $lk\leq k(N-d+1)$, i.e. $d\leq N-l+1$. Hence $\mathcal{C}_{i_0,l}(h)$ is a MSRD code  with minimum distance $N-l+1$, if and only if there is no $g\in P_{i_0,l}$ that is a right divisor of $h$ of degree $l\mu$.

The last equivalence for when $\nu\not=0$ is proved exactly as in the proof of Proposition \ref{prop:main reducible}$(i)$.
\\ $(iii)$ For $\nu=0$, all elements of $P_{i_0,l}$ have degree less than $l\mu$ which immediately implies the assertion.
\end{proof}

For $i_0=0$, the condition in Theorem \ref{thm:MSRD}$(ii)$ can be checked by applying the  norm $N_{K/F}$ of the field extension $K/F$, using the following result of Neri and Santonastaso. For $j\in\{1,\dots,r\}$, let $\hat h_{j,0}\in F^\times$ denote the constant coefficient of $\hat h_j$; note that $\hat h_{j,0}$ is indeed nonzero, since $\hat h_j$ is irreducible and $\hat h_j\not=x$.

\begin{theorem}\cite[Theorem 4.3]{NeriSan2026}\label{thm:NeriSan norm}
Assume Hypothesis \ref{hyp:h} and that $h$ has blocks of equal size. Let $g\in R$ be a monic right divisor of $h$ of degree $l\mu$, where $1\leq l<N$, and let $g_0$ be its constant coefficient. Then
$$N_{K/F}(g_0)=(-1)^{l\mu(n-1)}\prod_{j=1}^r \hat h_{j,0}^{l_js}$$
for some integers $l_1,\dots,l_r\geq 0$ with $l_1+\dots+l_r=l$.
\end{theorem}

\begin{corollary}\label{cor:norm}
Assume Hypothesis \ref{hyp:h} and that $h$ has blocks of equal size. Let $1\leq l<N$, $i_0=0$, $\nu\in K^\times$, and let $\rho:K\to K$ be a bijective $F'$-linear map. If
$$N_{K/F}\Big(\frac{x}{\nu\rho(x)}\Big)\not=(-1)^{l\mu(n-1)}\prod_{j=1}^r \hat h_{j,0}^{l_js}$$
for all $x\in K^\times$ and all integers $l_1,\dots,l_r\geq 0$ with $l_1+\dots+l_r=l$, then $\mathcal{C}_{0,l}(h)$ is an MSRD code with minimum distance $N-l+1$.
\end{corollary}

\begin{proof}
 Suppose that $\mathcal{C}_{0,l}(h)$ is not a MSRD code with minimum distance $N-l+1$, then  there is some $x\in K^\times$ and a monic right divisor $g$ of $h$ of degree $l\mu$ with constant coefficient $g_0=x\nu^{-1}\rho(x)^{-1}$ (Theorem \ref{thm:MSRD}$(ii)$). The assertion now follows immediately from Theorem \ref{thm:NeriSan norm}.
\end{proof}

\subsection{A comparison with the results from  \cite{NeriSan2026}}\label{rem:comparison}

 For the sake of the reader, we briefly compare our set-up with the main results and notation from  \cite{NeriSan2026}.

 Let us start with the notation. In \cite{NeriSan2026},  $K/F$ is denoted by $\mathbb{L}/\mathbb{K}$, our indeterminate $t$  by $x$ and our $x$ by $y$.

The polynomials $\hat h_1(x),\dots,\hat h_r(x)$ are called $F_1(y),\dots,F_t(y)$, so that $t=r$, and our $h$ corresponds to their $H_{\mathbf{F}}(x^n)$. Our ${\rm deg}(\hat h_j)$ is their $s$, their $m$ (the number of irreducible factors of each $F_i(x^n)$) is our $k$, and their $\ell=n/m$ is our $s$, the degree of $B_j$. Thus their $s\ell$ is our $\mu$, their $tm$ is our $N$, their $E(f_i)$ is our $B_i$, and their $k$ is our $l$. Our assumption that $h$ has blocks of equal size means exactly that $(\hat h_1,\dots,\hat h_r)$ is an $({\rm deg}(\hat h_1),k)$-admissible tuple in the sense of \cite[Definition 3.1]{NeriSan2026}.

For $i_0=0$ and $\rho\in{\rm Aut}(K)$, $\mathcal{C}_{0,l}(h)$ is the code $S_{n,s\ell,k}(\eta,\rho,\mathbf{F})$ of \cite[Definition 4.5]{NeriSan2026} with $\eta=\nu$, and their field $\mathbb{K}'=\mathbb{K}\cap\mathbb{L}^\rho$ is our $F_0$ for $F'={\rm Fix}(\rho)$.

In this case, \cite[Theorem 4.6]{NeriSan2026} gives a sufficient condition for this code to be a MSRD code, while
Theorem \ref{thm:MSRD}$(ii)$ gives a necessary and sufficient one. The condition of \cite[Theorem 4.6]{NeriSan2026} implies the condition of Corollary \ref{cor:norm} whenever $N_{K/F_0}(\rho(x))=N_{K/F_0}(x)$ for all $x\in K$, e.g. when $F$ is finite.
 For $\nu=0$, $\mathcal{C}_{i_0,l}(h)=\{a+Rh\,|\, {\rm deg}(a)<l\mu\}$ does not depend on $i_0$ and $\rho$; it is the code $S_{n,s\ell,k}(0,\rho,\mathbf{F})$ of \cite{NeriSan2026}, which for ${\rm deg}(\hat h_j)=1$ is a linearized Reed-Solomon code \cite{Matr2018}, cf. \cite[Remark 4.7]{NeriSan2026}.

 For $i_0\not=0$, or for $\rho\not\in{\rm Aut}(K)$, the codes $\mathcal{C}_{i_0,l}(h)$ are not covered by \cite{NeriSan2026}.

 On the other hand, the second family $D_{n,s\ell,k}(\gamma,\mathbf{F})$ of \cite[Definition 4.8]{NeriSan2026}, which generalizes the codes of Trombetti-Zhou type, is not of the form $\mathcal{C}_{i_0,l}(h)$: in
  $$\{a_0'+a_1t+\dots+a_{l\mu-1}t^{l\mu-1}+\gamma a_0''t^{l\mu}+Rh\,|\, a_i\in K,\ a_0',a_0''\in L'\},$$
the constant coefficient $a_0'$ only runs through the subfield $L'$ of $K$ with $[K:L']=2$, and the coefficient of $t^{l\mu}$ is $\gamma a_0''$ with $a_0''\in L'$ chosen independently of $a_0'$.

By the Remark in Section \ref{sec:codes}, the codes $S_{n,s\ell,l}(\eta,\rho,\mathbf{F})$ of \cite{NeriSan2026} with $r\leq l<N$ are spread sets of the algebras $\mathbb{S}_f(K,0,\eta,\rho)$ (by Proposition \ref{prop:similar isotopic}, any other $f$ with the same numbers $r_j$ gives an isotopic algebra), and for $\eta=0$ they are spread sets of Petit algebras. For $r=1$ this applies to the MRD codes of \cite[Section 4]{Pumpluen2026}.

\section{The idealisers and centralizers of our codes}\label{subsec:idealisers}

 Let $\mathcal{M}=\prod_{j=1}^rM_k(B_j)$ and $\mathcal{C}\subset\mathcal{M}$ be an $F_0$-linear sum-rank metric code. The \emph{left} and \emph{right idealisers} of $\mathcal{C}$ are defined as
$$I_l(\mathcal{C})=\{D\in\mathcal{M}| D\mathcal{C}\subset\mathcal{C}\},\quad I_r(\mathcal{C})=\{D\in\mathcal{M}| \mathcal{C}D\subset\mathcal{C}\}.$$
The \emph{centraliser} of $\mathcal{C}$ is
$${\rm Cent}(\mathcal{C})=\{D\in\mathcal{M}| DA=AD \text{ for all } A\in\mathcal{C}\},$$
and the \emph{center} of $\mathcal{C}$ is $Z(\mathcal{C})=I_l(\mathcal{C})\cap{\rm Cent}(\mathcal{C})$. That means for instance that $D=(D_1,\dots,D_r)\in I_l(\mathcal{C})$ if and only if $(D_1A_1,\dots,D_rA_r)\in\mathcal{C}$ for all $(A_1,\dots,A_r)\in\mathcal{C}$. These are subrings of $\mathcal{M}$, cf. \cite{SanZul2025}, \cite[Section 5.3]{NeriSan2026}. For $r=1$ we obtain the left and right idealisers, centraliser and center of a rank metric code, cf. for instance \cite[Section 6]{Pumpluen2026}.

We call two $F_0$-linear sum-rank metric codes $\mathcal{C},\mathcal{C}'\subset\mathcal{M}$ \emph{equivalent} if there exist a permutation $\pi$ of $\{1,\dots,r\}$ with $B_{\pi(j)}=B_j$ for all $j$, ring automorphisms $\varphi_j$ of $B_j$, acting on the entries of the matrices, and invertible elements $X=(X_j)_j$, $Y=(Y_j)_j$ of $\mathcal{M}$, such that
$$\mathcal{C}'=\{(X_jA_{\pi(j)}^{\varphi_j}Y_j)_j| A\in\mathcal{C}\}.$$
This is the notion of equivalence used in \cite[Section 5.3]{NeriSan2026} over finite fields, where transpositions of blocks are not allowed. For $r=1$ it is the notion of equivalence of \cite[Section 6]{Pumpluen2026}.

 Put $\psi(A)=(A_{\pi(1)}^{\varphi_1},\dots,A_{\pi(r)}^{\varphi_r})$. Then $\psi:\mathcal{M}\to \mathcal{M}$ is a ring automorphism, and $\mathcal{C}'=X\psi(\mathcal{C})Y$. The left and right idealisers are invariants of equivalent codes, up to isomorphism, and so are the centralisers and centers of equivalent codes containing the identity. This was noted in \cite[Section 6]{Pumpluen2026} for rank metric codes over arbitrary fields, and in \cite{SanZul2025}, \cite[Proposition 5.32]{NeriSan2026} for sum-rank metric codes over finite fields.

\begin{lemma}\label{le:invariants}
Let $\mathcal{C},\mathcal{C}'\subset\mathcal{M}$ be equivalent $F_0$-linear sum-rank metric codes, with $\mathcal{C}'=X\psi(\mathcal{C})Y$ as above.
\\ $(i)$ $I_l(\mathcal{C}')=X\psi(I_l(\mathcal{C}))X^{-1}$ and $I_r(\mathcal{C}')=Y^{-1}\psi(I_r(\mathcal{C}))Y$.
\\ $(ii)$ If both $\mathcal{C}$ and $\mathcal{C}'$ contain the identity $1=(I_k,\dots,I_k)$, then
$${\rm Cent}(\mathcal{C}')=X\psi({\rm Cent}(\mathcal{C}))X^{-1}\quad\text{and}\quad Z(\mathcal{C}')=X\psi(Z(\mathcal{C}))X^{-1}.$$
\end{lemma}

\begin{proof}
Since $\psi$ is a ring automorphism of $\mathcal{M}$, we have $I_l(\psi(\mathcal{C}))=\psi(I_l(\mathcal{C}))$, $I_r(\psi(\mathcal{C}))=\psi(I_r(\mathcal{C}))$, ${\rm Cent}(\psi(\mathcal{C}))=\psi({\rm Cent}(\mathcal{C}))$ and $Z(\psi(\mathcal{C}))=\psi(Z(\mathcal{C}))$. Put $\mathcal{D}=\psi(\mathcal{C})$, so that $\mathcal{C}'=X\mathcal{D}Y$.
\\ $(i)$ For $D\in\mathcal{M}$ we have $DX\mathcal{D}Y\subset X\mathcal{D}Y$ if and only if $X^{-1}DX\mathcal{D}\subset\mathcal{D}$, i.e. if and only if $X^{-1}DX\in I_l(\mathcal{D})$. Similarly, $X\mathcal{D}YD\subset X\mathcal{D}Y$ if and only if $\mathcal{D}YDY^{-1}\subset\mathcal{D}$, i.e. if and only if $YDY^{-1}\in I_r(\mathcal{D})$.
\\ $(ii)$ Put $\mathcal{D}''=X\mathcal{D}X^{-1}$ and $W=XY$. Then $\mathcal{C}'=\mathcal{D}''W$. Since $1=\psi(1)\in\mathcal{D}$, we have $1\in\mathcal{D}''$, and hence $W\in\mathcal{C}'$. Since $1\in\mathcal{C}'$, there is $A\in\mathcal{D}''$ with $AW=1$, so $W^{-1}=A\in\mathcal{D}''$.

We show that ${\rm Cent}(\mathcal{C}')={\rm Cent}(\mathcal{D}'')$: Let $D\in{\rm Cent}(\mathcal{C}')$. Then $D$ commutes with $W\in\mathcal{C}'$, and for all $A\in\mathcal{D}''$ we get $DAW=AWD=ADW$, hence $DA=AD$, as $W$ is invertible. So $D\in{\rm Cent}(\mathcal{D}'')$.

Conversely, let $D\in{\rm Cent}(\mathcal{D}'')$. Then $D$ commutes with $W^{-1}\in\mathcal{D}''$, hence with $W$, and therefore with every $AW\in\mathcal{C}'$. So $D\in{\rm Cent}(\mathcal{C}')$.
Hence ${\rm Cent}(\mathcal{C}')={\rm Cent}(X\mathcal{D}X^{-1})=X{\rm Cent}(\mathcal{D})X^{-1}=X\psi({\rm Cent}(\mathcal{C}))X^{-1}$. Together with $(i)$, we obtain
$$Z(\mathcal{C}')=I_l(\mathcal{C}')\cap{\rm Cent}(\mathcal{C}')=X\psi(I_l(\mathcal{C}))X^{-1}\cap X\psi({\rm Cent}(\mathcal{C}))X^{-1}=X\psi(Z(\mathcal{C}))X^{-1}.$$
\end{proof}

 Let $\mathcal{C}=\mathcal{C}_{i_0,l}(h)$. Then $\mathcal{C}_{i_0,l}(h)\subset R/Rh$ and so by using the isomorphism $R/Rh\cong\mathcal{M}$ of Lemma \ref{le:CRT}$(i)$ we can identify the elements in the code with skew polynomials of degree less than ${\rm deg}(h)=N\mu$.
  Then we can also write
$$I_l(\mathcal{C})=\{g\in R/Rh\,|\, g\mathcal{C}\subset\mathcal{C}\},\quad I_r(\mathcal{C})=\{g\in R/Rh\,|\, \mathcal{C}g\subset\mathcal{C}\}.$$
$${\rm Cent}(\mathcal{C})=\{g\in R/Rh \,|\, ga=ag \text{ for all } a\in\mathcal{C}\},\quad Z(\mathcal{C})=I_l(\mathcal{C})\cap{\rm Cent}(\mathcal{C}),$$
where all products are taken in $R/Rh$.

 We know that when $i_0\not=0$, then $1\in\mathcal{C}_{i_0,l}(h)$.
When $i_0=0$ on the other hand, then $1\not\in\mathcal{C}_{i_0,l}(h)$ and we construct an equivalent code containing the identity.

\begin{lemma}\label{le:t inverse}
 Let $i_0=0$ and $l\mu\geq 2$. Then the code
  $$\mathcal{C}_{0,l}(h)t^{-1}=\Big\{d_0t^{-1}+\sum_{i=1}^{l\mu-1}d_it^{i-1}+\nu\rho(d_0)t^{l\mu-1}+Rh\Big| d_i\in K\Big\}$$
is  equivalent to $\mathcal{C}_{0,l}(h)$ and contains the identity.
 \end{lemma}

 \begin{proof}
Since  $i_0=0$ and $l\mu\geq 2$, we have $t\in\mathcal{C}_{0,l}(h)$. Since $\hat h(0)\not=0$, we can write $h(t)=tu+\hat h(0)$ with $u\in F[t]$, so $t$ is a unit in $R/Rh$ with inverse $t^{-1}=-\hat h(0)^{-1}u+Rh$. As already observed in the proof of \cite[Theorem 5.36]{NeriSan2026}, in this case the code $\mathcal{C}_{0,l}(h)t^{-1}$
contains $1$, and it is equivalent to $\mathcal{C}_{0,l}(h)$: Let $\Psi:R/Rh\to\prod_{j=1}^rM_k(B_j)$, $\Psi(a+Rh)=(M_a^{(1)},\dots,M_a^{(r)})$, be the isomorphism of Lemma \ref{le:CRT}$(i)$, and put $Y_j=M^{(j)}_{t^{-1}}$. Since $t^{-1}$ is a unit, each $Y_j$ is an invertible matrix, and since $\Psi$ is multiplicative, $\Psi(at^{-1})=(M_a^{(1)}Y_1,\dots,M_a^{(r)}Y_r)$ for all $a\in R/Rh$. Hence
$$\Psi(\mathcal{C}_{0,l}(h)t^{-1})=\{(A_1Y_1,\dots,A_rY_r)| (A_1,\dots,A_r)\in\Psi(\mathcal{C}_{0,l}(h))\},$$
which is an equivalence with $\pi=id$, $\varphi_j=id$ and $X_j=I_k$ for all $j$.
\end{proof}

\begin{theorem}\label{thm:idealisers}
Assume Hypothesis \ref{hyp:h} and that $h$ has blocks of equal size $\mu$, with $N=rk$. Let $\mathcal{C}=\mathcal{C}_{i_0,l}(h)$ with $\nu\not=0$, $l\mu\geq 3$ and $2l\leq N$. Then
$$I_l(\mathcal{C})=\{c+Rh\,|\, c\in K \text{ and } \rho(cd)=c\rho(d) \text{ for all } d\in K\},$$
$$I_r(\mathcal{C})=\{c+Rh\,|\, c\in K \text{ and } \rho(d\sigma^{i_0}(c))=\rho(d)\sigma^{l\mu}(c) \text{ for all } d\in K\}.$$
\end{theorem}

\begin{proof}
Since all elements of $P_{i_0,l}$ have degree at most $l\mu<N\mu$, an element of $R/Rh$ lies in $\mathcal{C}$ if and only if its representative lies in $P_{i_0,l}$. This means it has degree at most $l\mu$ and its coefficient of $t^{l\mu}$ equals $\nu\rho$ applied to its coefficient of $t^{i_0}$. Note that $2l\mu\leq N\mu$.

We first show that every $g\in I_l(\mathcal{C})$ and every $g\in I_r(\mathcal{C})$ lies in $K$. Let $ J=\{1,\dots,l\mu-1\}$.

\emph{Case 1: $i_0\not=0$.} Then $1\in P_{i_0,l}$, and $t^j\in P_{i_0,l}$ for all $j\in J$ with $j\not=i_0$. Let $g\in I_l(\mathcal{C})$. Then $g=g1\in\mathcal{C}$, so $g=\sum_{i=0}^{l\mu-1}g_it^i+\nu\rho(g_{i_0})t^{l\mu}$. For $j\in J$, we know that
$$gt^j=\sum_{i=0}^{l\mu-1}g_it^{i+j}+\nu\rho(g_{i_0})t^{l\mu+j}\in P_{i_0,l}$$
 has degree less than $2l\mu\leq N\mu$. Comparing coefficients, we obtain
\\ (1) $\nu\rho(g_{i_0})=0$, hence $g_{i_0}=0$, since $\nu\not=0$ and $\rho$ is injective;
\\ (2) $g_i=0$ for all $i$ with $l\mu-j<i\leq l\mu-1$;
\\ (3) $g_{l\mu-j}=\nu\rho(g_{i_0-j})$, where we put $g_i=0$ for $i<0$.

 If $i_0\not=l\mu-1$, then $j=l\mu-1\in J$, so $g_i=0$ for $i\geq 2$ by (2), and $g_1=\nu\rho(g_{i_0-l\mu+1})=0$ by (3), since $i_0-l\mu+1<0$.
If $i_0=l\mu-1$, then $j=l\mu-2\in J$, since $l\mu\geq 3$. Thus $g_i=0$ for $i\geq 3$ by (2), and $g_2=\nu\rho(g_1)$ by (3). If $l\mu=3$, then $g_2=g_{i_0}=0$ by (1). If $l\mu\geq 4$, then $j=l\mu-3\in J$, and (3) yields $0=g_3=\nu\rho(g_2)$, so again $g_2=0$. In both cases $g_1=0$.
\\ Hence $g=g_0\in K$. For $g\in I_r(\mathcal{C})$ the same argument applies to
$$t^jg=\sum_{i=0}^{l\mu-1}\sigma^j(g_i)t^{i+j}+\sigma^j(\nu\rho(g_{i_0}))t^{l\mu+j},$$
since $\sigma^j$ is bijective.

\emph{Case 2:  $i_0=0$.} Then $t^j\in P_{0,l}$ for all $j$, $1\leq j\leq l\mu-1$, in particular we have $t,t^2\in P_{0,l}$ because $l\mu\geq 3$. By the proof of Lemma \ref{le:t inverse}, $t$ is a unit in $R/Rh$.

Let $g\in I_l(\mathcal{C})$ and let $p_1\in P_{0,l}$ be the representative of $gt$, so that $p_1=\sum_{i=0}^{l\mu-1}a_it^i+\nu\rho(a_0)t^{l\mu}$. Then $gt^2+Rh=p_1t+Rh$, and since ${\rm deg}(p_1t)\leq l\mu+1<N\mu$, the polynomial $p_1t$ is the representative of $gt^2$ and lies in $P_{0,l}$. As ${\rm deg}(p_1t)\leq l\mu$, we get $\nu\rho(a_0)=0$, i.e. $a_0=0$. Then $p_1t$ has constant coefficient $0$, so its coefficient $a_{l\mu-1}$ of $t^{l\mu}$ is $\nu\rho(0)=0$. Hence $p_1=bt$ with $b=\sum_{i=1}^{l\mu-2}a_it^{i-1}$, and $g+Rh=p_1t^{-1}+Rh=b+Rh$. Thus $g=\sum_{i=0}^{l\mu-3}g_it^i$. Now
$$gt^{l\mu-1}=\sum_{i=0}^{l\mu-3}g_it^{i+l\mu-1}$$
has degree less than $2l\mu\leq N\mu$ and lies in $P_{0,l}$. Hence $g_i=0$ for $i\geq 2$. Since the constant coefficient of $gt^{l\mu-1}$ is $0$, we get $g_1=\nu\rho(0)=0$ (note $g_1$ is the coefficient of $t^{l\mu}$). So $g=g_0\in K$.

For $g\in I_r(\mathcal{C})$ we can argue analogously employing $tg$ and $t^2g$: if $p_1$ is the representative of $tg$, then $tp_1=\sum_{i=0}^{l\mu-1}\sigma(a_i)t^{i+1}+\sigma(\nu\rho(a_0))t^{l\mu+1}\in P_{0,l}$ gives $a_0=0$ and $a_{l\mu-1}=0$, so $p_1=tb'$ with $b'=\sum_{i=1}^{l\mu-2}\sigma^{-1}(a_i)t^{i-1}$, and $g=b'$. Then $t^{l\mu-1}g=\sum_{i=0}^{l\mu-3}\sigma^{l\mu-1}(g_i)t^{i+l\mu-1}\in P_{0,l}$ yields $g=g_0\in K$.

Finally, let $c\in K$. For $a=\sum_{i=0}^{l\mu-1}d_it^i+\nu\rho(d_{i_0})t^{l\mu}\in P_{i_0,l}$ we have
$$ca=\sum_{i=0}^{l\mu-1}cd_it^i+c\nu\rho(d_{i_0})t^{l\mu},\quad ac=\sum_{i=0}^{l\mu-1}d_i\sigma^i(c)t^i+\nu\rho(d_{i_0})\sigma^{l\mu}(c)t^{l\mu}.$$
Thus $ca\in P_{i_0,l}$ for all $a$, if and only if $c\nu\rho(d)=\nu\rho(cd)$ for all $d\in K$. Furthermore, we have $ac\in P_{i_0,l}$ for all $a$, if and only if $\nu\rho(d)\sigma^{l\mu}(c)=\nu\rho(d\sigma^{i_0}(c))$ for all $d\in K$. Since $\nu\not=0$, this proves the assertion.
\end{proof}

\begin{corollary}\label{cor:idealisers finite}
Let $F=\mathbb{F}_q$, $q=p^e$, $K=\mathbb{F}_{q^n}$, $\sigma(x)=x^q$ and $\rho(x)=x^{p^{a}}$ for some $0\leq a<ne$. Under the assumptions of Theorem \ref{thm:idealisers}, we have
$$|I_l(\mathcal{C}_{i_0,l}(h))|=p^{{\rm gcd}(ne,a)},\quad |I_r(\mathcal{C}_{i_0,l}(h))|= p^{{\rm gcd}(ne,a+(i_0-l\mu)e)}.$$
\end{corollary}

\begin{proof}
By Theorem \ref{thm:idealisers}, we have $I_l(\mathcal{C}_{i_0,l}(h))=\{c+Rh| c\in E_l\}$ and $I_r(\mathcal{C}_{i_0,l}(h))=\{c+Rh| c\in E_r\}$ with
$E_l=\{c\in K| \rho(cd)=c\rho(d)\text{ for all } d\in K\}$ and $ E_r=\{c\in K| \rho(d\sigma^{i_0}(c))=\rho(d)\sigma^{l\mu}(c)\text{ for all } d\in K\}.$

Since the map $K\to R/Rh$, $c\mapsto c+Rh$, is injective, we have $|I_l(\mathcal{C}_{i_0,l}(h))|=|E_l|$ and $|I_r(\mathcal{C}_{i_0,l}(h))|=|E_r|$.

Since $\rho$ is an automorphism of $K$, we have $\rho(cd)=\rho(c)\rho(d)$, hence $c\in E_l$ if and only if $\rho(c)=c$ (take $d=1$). Thus $E_l={\rm Fix}(\rho)$.

 Furthermore, we have $\rho(d\sigma^{i_0}(c))=\rho(d)\rho(\sigma^{i_0}(c))$, hence $c\in E_r$ if and only if $\rho(\sigma^{i_0}(c))=\sigma^{l\mu}(c)$, i.e. if and only if $c$ is fixed by $\sigma^{-l\mu}\circ\rho\circ\sigma^{i_0}$. The group ${\rm Aut}(K)$ is cyclic, generated by the Frobenius automorphism $\phi(x)=x^p$, and $\sigma=\phi^e$, $\rho=\phi^a$. Therefore $\sigma^{-l\mu}\circ\rho\circ\sigma^{i_0}=\phi^{a+(i_0-l\mu)e}$, and $E_r={\rm Fix}(\phi^{a+(i_0-l\mu)e})$.

Finally, ${\rm Aut}(K)$ has order $ne$, so for every integer $c$ the automorphism $\phi^c$ generates the same subgroup as $\phi^{{\rm gcd}(ne,c)}$. Hence ${\rm Fix}(\phi^c)={\rm Fix}(\phi^{{\rm gcd}(ne,c)})=\mathbb{F}_{p^{{\rm gcd}(ne,c)}}$. With $c=a$, respectively $c=a+(i_0-l\mu)e$, this shows the assertions.
\end{proof}

 For $i_0=0$, Corollary \ref{cor:idealisers finite} is \cite[Theorem 5.36]{NeriSan2026} for $\eta\not=0$.

\begin{remark}
Let $F=\mathbb{F}_q$, $q=p^e$, $K=\mathbb{F}_{q^n}$.
For the codes $S_{n,s,k}(\eta,id,\mathbf{F})$ of \cite{NeriSan2026} (i.e. $i_0=0$ and $\rho=id$), Corollary \ref{cor:idealisers finite} gives $|I_l(S_{n,s,k}(\eta,id,\mathbf{F}))|=q^n$ and $|I_r(S_{n,s,k}(\eta,id,\mathbf{F}))|=q^{{\rm gcd}(n,l\mu)}$.

  On the other hand, when  $\rho=id$ and $i_0\not=0$, we  obtain $|I_l(\mathcal{C}_{i_0,l}(h))|=q^n$ and $|I_r(\mathcal{C}_{i_0,l}(h))|=q^{{\rm gcd}(n,l\mu-i_0)}$.

   Thus whenever ${\rm gcd}(n,l\mu-i_0)\not={\rm gcd}(n,l\mu)$, the idealisers of $\mathcal{C}_{i_0,l}(h)$ are different to the idealisers of the codes $S_{n,s,k}(\eta,id,\mathbf{F})$ of \cite{NeriSan2026}. Hence our codes are new, \emph{provided that} they are MSRD codes, i.e. provided the condition of Theorem \ref{thm:MSRD}$(ii)$ holds.
\end{remark}

To compare our codes with those of \cite{NeriSan2026}, we also need to know the idealisers of the second family of \cite{NeriSan2026}.
Let $L'\subset K$ be a subfield with $[K:L']=2$ and $\gamma\in K^\times$, and let
$$\mathcal{D}_{l}(h)=\{a_0'+a_1t+\dots+a_{l\mu-1}t^{l\mu-1}+\gamma a_0''t^{l\mu}+Rh\,|\, a_i\in K,\ a_0',a_0''\in L'\}$$
be the code $D_{n,s\ell,k}(\gamma,\mathbf{F})$ of \cite[Definition 4.8]{NeriSan2026}, written in our notation.

\begin{lemma}\label{le:idealisers D}
Assume Hypothesis \ref{hyp:h} and that $h$ has blocks of equal size, with $l\mu\geq 3$ and $2l\leq N$.  Then $I_l(\mathcal{D}_l(h))=I_r(\mathcal{D}_l(h))=\{c+Rh\,|\, c\in L'\}\cong L'$.
\end{lemma}

\begin{proof}
We argue as in the proof of Theorem \ref{thm:idealisers}. Let $g\in I_l(\mathcal{D}_l(h))$. As $1\in\mathcal{D}_l(h)$, we have $g=g1\in\mathcal{D}_l(h)$, so $g=g_0+\sum_{i=1}^{l\mu-1}g_it^i+\gamma g_0''t^{l\mu}$ with $g_0,g_0''\in L'$.

Since $t^j\in\mathcal{D}_l(h)$ for $1\leq j\leq l\mu-1$, and $gt^j$ has degree less than $2l\mu\leq N\mu$, we get $gt^j\in\mathcal{D}_l(h)$ as a polynomial. For $j=1$ this gives $\gamma g_0''=0$, and for $j=l\mu-1$ it gives $g_i=0$ for $i\geq 2$. Moreover $\gamma t^{l\mu}\in\mathcal{D}$, and $g\gamma t^{l\mu}=g_0\gamma t^{l\mu}+g_1\sigma(\gamma)t^{l\mu+1}\in\mathcal{D}_l(h)$ yields $g_1=0$. Hence $g=g_0\in L'$. Conversely, for $c\in L'$ we have $c\mathcal{D}_l(h)\subset\mathcal{D}_l(h)$.

The right idealiser is computed in the same way, using that $\sigma^{l\mu}(L')=L'$.
\end{proof}

\begin{theorem}\label{thm:centraliser}
Assume Hypothesis \ref{hyp:h} and that $h$ has blocks of equal size $\mu$, with $\nu\not=0$, $l\mu\geq 3$ and $2l\leq N$. If $i_0=1$ and $l\mu=3$, assume moreover that $n$ is odd. Let $\mathcal{C}=\mathcal{C}_{i_0,l}(h)$ if $i_0\not=0$, and $\mathcal{C}=\mathcal{C}_{0,l}(h)t^{-1}$ if $i_0=0$. Then
$${\rm Cent}(\mathcal{C})=\{g+Rh| g\in F[t^n]\}\cong F[x]/(\hat h(x))\cong\prod_{j=1}^rE_{\hat h_j},$$
and
$$Z(\mathcal{C})=\{c+Rh| c\in F \text{ and } \rho(cd)=c\rho(d) \text{ for all } d\in K\}.$$
In particular, if $\rho\in{\rm Aut}(K)$, then $Z(\mathcal{C})\cong F\cap{\rm Fix}(\rho)$.
\end{theorem}

\begin{proof}
By assumption we know that  $1\in\mathcal{C}$.

Since $F[t^n]$ is the center of $R$, every $g+Rh$ with $g\in F[t^n]$ commutes with all elements of $R/Rh$, and in particular lies in ${\rm Cent}(\mathcal{C})$. Conversely, let $g+Rh\in{\rm Cent}(\mathcal{C})$, where $g=\sum_ig_it^i$ has degree less than $N\mu$.

In all cases, $K\subset\mathcal{C}$: for $i_0\not=0$, choose $d_0=\alpha$ and all other $d_i=0$; for $i_0=0$, choose $d_1=\alpha$ and all other $d_i=0$. For $\alpha\in K$, the polynomial
$$\alpha g-g\alpha=\sum_i(\alpha-\sigma^i(\alpha))g_it^i$$
has degree less than $N\mu$ and lies in $Rh$, hence is zero. So $g_i=0$ unless $\sigma^i=id$, i.e. unless $n$ divides $i$. Thus $g\in K[t^n]$.

Next, let $j\geq 1$ with $t^j\in\mathcal{C}$. Since $g\in K[t^n]$, we have $t^jg=\sigma^j(g)t^j$, where $\sigma^j(g)$ is obtained by applying $\sigma^j$ to the coefficients of $g$. Hence $(\sigma^j(g)-g)t^j=t^jg-gt^j\in Rh$. As $t$ is a unit in $R/Rh$, we get $\sigma^j(g)-g\in Rh$, and since this polynomial has degree less than $N\mu$, $\sigma^j(g)=g$, i.e. all coefficients of $g$ lie in ${\rm Fix}(\sigma^j)$.

If $i_0\geq 2$, or if $i_0=0$, then $t\in\mathcal{C}$ (for $i_0=0$, choose $d_2=1$ and all other $d_i=0$, using $l\mu\geq 3$). Hence $g\in F[t^n]$. If $i_0=1$ and $l\mu\geq 4$, then $t^2,t^3\in\mathcal{C}$, so the coefficients of $g$ lie in ${\rm Fix}(\sigma^2)\cap{\rm Fix}(\sigma^3)={\rm Fix}(\sigma)=F$. If $i_0=1$, $l\mu=3$ and $n$ is odd, then $t^2\in\mathcal{C}$ and ${\rm Fix}(\sigma^2)=F$. In all cases $g\in F[t^n]$. This proves the formula for ${\rm Cent}(\mathcal{C})$. The isomorphisms follow from $F[t^n]\cong F[x]$, $Rh\cap F[t^n]=\hat h(t^n)F[t^n]$ and the Chinese Remainder Theorem, as the $\hat h_j$ are pairwise coprime.

For the center, note that $I_l(\mathcal{C}_{0,l}(h)t^{-1})=I_l(\mathcal{C}_{0,l}(h))$, since $g\mathcal{C}_{0,l}(h)t^{-1}\subset\mathcal{C}_{0,l}(h)t^{-1}$ if and only if $g\mathcal{C}_{0,l}(h)\subset\mathcal{C}_{0,l}(h)$. By Theorem \ref{thm:idealisers}, in all cases $I_l(\mathcal{C})=\{c+Rh| c\in K \text{ and } \rho(cd)=c\rho(d) \text{ for all } d\in K\}$. A constant $c\in K$ lies in $F[t^n]$ if and only if $c\in F$. Hence $Z(\mathcal{C})=I_l(\mathcal{C})\cap{\rm Cent}(\mathcal{C})$ is as stated. If $\rho\in{\rm Aut}(K)$, then $\rho(cd)=c\rho(d)$ for all $d$ if and only if $\rho(c)=c$.
\end{proof}

\begin{corollary}\label{cor:centraliser finite}
Let $F=\mathbb{F}_q$, $q=p^e$, $K=\mathbb{F}_{q^n}$, and $\rho(x)=x^{p^a}$ for some $0\leq a<ne$. Under the assumptions of Theorem \ref{thm:centraliser}, we have
$$|{\rm Cent}(\mathcal{C})|=q^{r\mu},\quad |Z(\mathcal{C})|=p^{{\rm gcd}(e,a)}.$$
\end{corollary}

\begin{proof}
Here $s=1$, so ${\rm deg}(\hat h_j)=\mu$ and $E_{\hat h_j}\cong\mathbb{F}_{q^\mu}$ for all $j$.  Moreover, ${\rm Fix}(\rho)=\mathbb{F}_{p^{{\rm gcd}(ne,a)}}$ as in the proof of Corollary \ref{cor:idealisers finite}, so $F\cap{\rm Fix}(\rho)=\mathbb{F}_{p^e}\cap\mathbb{F}_{p^{{\rm gcd}(ne,a)}}=\mathbb{F}_{p^{{\rm gcd}(e,a)}}$.
\end{proof}

\begin{remark}
$(i)$ The centraliser ${\rm Cent}(\mathcal{C})$ is the center of $R/Rh$, so it is the same for all codes $\mathcal{C}_{i_0,l}(h)$, independently of $i_0$, $\nu$ and $\rho$. It is also the same as for the codes of \cite{NeriSan2026} with the same parameters \cite[Theorems 5.36 and 5.37]{NeriSan2026}. It therefore cannot be used to distinguish these codes.
\\ $(ii)$ The center $Z(\mathcal{C})$ only depends on $\rho$, not on $i_0$. For $i_0=0$ and $\rho\in{\rm Aut}(K)$, Theorem \ref{thm:centraliser} recovers the center computed in \cite[Theorem 5.36]{NeriSan2026}.
  \\ $(iii)$ For instance, let $\rho(x)=x+b\sigma(x)$ with $b\not=0$, then we have $\rho(cd)=c\rho(d)$ for all $d$ if and only if $\sigma(c)=c$, so $Z(\mathcal{C})\cong F$ and $I_l(\mathcal{C})\cong F$.
\end{remark}

\section{Using norms to obtain conditions for MSRD and MDS codes}
\label{sec:norms}

\subsection{The set $D_{l,i_0}(h)$}\label{subsec:fibres}

 We can rewrite the condition of Theorem \ref{thm:MSRD}$(ii)$ to a condition on norms, involving  the set $D_{l,i_0}(h)$ of  all the nonzero $i_0$th coefficients of monic skew polynomials that are right divisors of $h$ of degree $l\mu$.

\begin{lemma}\label{le:fibres}
Assume Hypothesis \ref{hyp:h} and that $h$ has blocks of equal size. Let $1\leq l<N$, $i_0\in\{0,\dots,l\mu-1\}$, and put
$$g={\rm gcd}(n,l\mu-i_0),\quad E_g={\rm Fix}(\sigma^g).$$
\\ (i) The set
$D_{l,i_0}(h)$ is a union of cosets  of ${\rm ker}(N_{K/E_g})$.
\\ (ii) If $d\in D_{l,i_0}(h)$ and $y\in K^\times$ satisfies $N_{K/E_g}(y)=N_{K/E_g}(d)$, then $y\in D_{l,i_0}(h)$.
\end{lemma}

\begin{proof}
 $(i)$ We will use that for every monic right divisor $s(t)$ of $h(t)$ and all $c\in K^\times$, also $cs(t)c^{-1}$ is a right divisor of $h(t)$. After scaling $cs(t)c^{-1}$ so that it is a monic polynomial, the $i_0$th coefficient is given by $s_{i_0}$ times an element of norm one.

Let $s(t)=\sum_{i=0}^{l\mu}s_it^i$ be a monic right divisor of $h(t)$ of degree $l\mu$ with $s_{i_0}\not=0$, and let $c\in K^\times$. Write $h(t)=q(t)s(t)$. Since $h(t)$ is central, we have
$$h(t)=ch(t)c^{-1}=(cq(t)c^{-1})(cs(t)c^{-1}),$$
so $cs(t)c^{-1}$, and hence every left scalar multiple of it, is a right divisor of $h(t)$. Since $t^ic^{-1}=\sigma^i(c)^{-1}t^i$, we get
$$cs(t)c^{-1}=\sum_{i=0}^{l\mu}s_ic\sigma^i(c)^{-1}t^i,$$
which has leading coefficient $c\sigma^{l\mu}(c)^{-1}$. Thus
$$\tilde s(t)=\sigma^{l\mu}(c)c^{-1}\cdot cs(t)c^{-1}=\sum_{i=0}^{l\mu}s_i\frac{\sigma^{l\mu}(c)}{\sigma^i(c)}t^i$$
is again a monic right divisor of $h(t)$ of degree $l\mu$, and its $i_0$th coefficient is
$$s_{i_0}\frac{\sigma^{l\mu}(c)}{\sigma^{i_0}(c)}=s_{i_0}\sigma^{i_0}\Big(\frac{\sigma^{l\mu-i_0}(c)}{c}\Big)\in D_{l,i_0}(h)$$
 for all $c\in K^\times$.

Since $g={\rm gcd}(n,l\mu-i_0)$, the automorphism $\sigma^{l\mu-i_0}$ generates ${\rm Gal}(K/E_g)=\langle\sigma^g\rangle$. In particular $N_{K/E_g}(\sigma^{l\mu-i_0}(c))=N_{K/E_g}(c)$. Since $N_{K/E_g}$ commutes with $\sigma^{i_0}$, we get
$$N_{K/E_g}(\frac{\sigma^{l\mu}(c)}{\sigma^{i_0}(c)})=\sigma^{i_0}\Big(\frac{N_{K/E_g}(\sigma^{l\mu-i_0}(c))}{N_{K/E_g}(c)}\Big)=1.$$
Conversely, Hilbert's Theorem 90, applied to the cyclic extension $K/E_g$ with generator $\sigma^{l\mu-i_0}$, implies that
$${\rm ker}(N_{K/E_g})=\{\sigma^{l\mu-i_0}(c)/c\,|\, c\in K^\times\},$$
and $\sigma^{i_0}({\rm ker}(N_{K/E_g}))={\rm ker}(N_{K/E_g})$. Therefore we obtain that
$$\{\frac{\sigma^{l\mu}(c)}{\sigma^{i_0}(c)}\,|\, c\in K^\times\}={\rm ker}(N_{K/E_g})$$ and $s_{i_0}{\rm ker}(N_{K/E_g})\subset D_{l,i_0}(h)$ for every $s_{i_0}\in D_{l,i_0}(h)$. That is, $D_{l,i_0}(h)$ is a union of cosets of ${\rm ker}(N_{K/E_g})$.
\\ $(ii)$ If $N_{K/E_g}(y)=N_{K/E_g}(d)$, then $y/d\in{\rm ker}(N_{K/E_g})$, so $y\in d{\rm ker}(N_{K/E_g})$, which lies in $D_{l,i_0}(h)$ by $(i)$.
\end{proof}

This gives us a second description for when $\mathcal{C}_{i_0,l}(h)$ is an MSRD code with minimum distance $N-l+1$.

\begin{theorem}\label{thm:norm all i0}
Assume Hypothesis \ref{hyp:h} and that $h$ has blocks of equal size. Let $1\leq l<N$, $i_0\in\{0,\dots,l\mu-1\}$, $g={\rm gcd}(n,l\mu-i_0)$, $E_g={\rm Fix}(\sigma^g)$ and $\nu\in K^\times$. Then $\mathcal{C}_{i_0,l}(h)$ is an MSRD code with minimum distance $N-l+1$ if and only if
$$N_{K/E_g}\Big(\frac{x}{\nu\rho(x)}\Big)\not\in N_{K/E_g}(D_{l,i_0}(h))$$
for all $ x\in K^\times$.
\end{theorem}

\begin{proof}
If $x/(\nu\rho(x))\in D_{l,i_0}(h)$, then  trivially $N_{K/E_g} (x/(\nu\rho(x)))\in N_{K/E_g}(D_{l,i_0}(h))$.

Conversely, if $N_{K/E_g}(x/(\nu\rho(x)))=N_{K/E_g}(d)$ with $d\in D_{l,i_0}(h)$, then $x/(\nu\rho(x))\in D_{l,i_0}(h)$ by Lemma \ref{le:fibres}. Now the assertion follows from Theorem \ref{thm:MSRD}$(ii)$.
\end{proof}

For $i_0=0$ we have $g={\rm gcd}(n,l\mu)$, and Theorem \ref{thm:norm all i0} refines the norm method of \cite{NeriSan2026}, since it uses the norm to $E_g$ instead of the norm to $F$, and indeed gives an equivalence.

Put
$$W_\rho=\Big\{N_{K/E_g}\Big(\frac{x}{\rho(x)}\Big)\Big| x\in K^\times\Big\}\subset E_g^\times.$$
 We now show that when $F=\mathbb F_q$,  $q=p^e$ for odd $p$,  then for $\rho\in{\rm Aut}(K)$, $W_\rho\subset E_g^\times$ is always a proper subgroup.

  We also show that for finite fields $F=\mathbb F_q$, a bijective linear map $\rho:K\to K$ that satisfies $\{N_{K/E_g}(x/\rho(x))\,|\, x\in K^\times \}=E_g^\times$ can never be used to construct an MSRD code. This may explain why examples with $\rho\not\in{\rm Aut}(K)$ are hard to find for finite fields.
Note that over finite fields, $N_{K/E_g}(K^\times)=E_g^\times$.
 so that $D_{l,i_0}(h)=K^\times$ is equivalent to $N_{K/E_g}(D_{l,i_0}(h))=E_g^\times$ by Lemma \ref{le:fibres}.

Corollary \ref{cor:never} gives some more detailed information on how to find examples over finite fields.

\begin{corollary}\label{cor:never}
Let  $F=\mathbb F_q$ and  $K=\mathbb F_{q^n}$.
\\
$(i)$ If $D_{l,i_0}(h)=K^\times$, then $\mathcal{C}_{i_0,l}(h)$ is not an MSRD code with minimum distance $N-l+1$ for any choice of $\nu\in K^\times$ and  $\rho$.
\\ $(ii)$ If $D_{l,i_0}(h)\not=\emptyset$ and $W_\rho=E_g^\times$, then $\mathcal{C}_{i_0,l}(h)$ is not an MSRD code with minimum distance $N-l+1$ for any choice of $\nu\in K^\times$.
  \\ $(iii)$ Let $q=p^e$,  $p$ odd, and let $\rho(x)=x^{p^a}$. Then $W_\rho=(E_g^\times)^{p^a-1}$ is a subgroup of $E_g^\times$ of index ${\rm gcd}(p^a-1,q^g-1)$.
\end{corollary}

\begin{proof}
$(i)$ Theorem \ref{thm:norm all i0},  would require that we have
$$N_{K/E_g}(\frac{x}{\nu\rho(x)})\notin N_{K/E_g}(K^\times)=E_g^\times$$
for every $x\in K^\times$. This  is clearly impossible.
 \\ $(ii)$ Choose $d\in D_{l,i_0}(h)$. Since $W_\rho=E_g^\times$, there is $x\in K^\times$ such that
$$N_{K/E_g}\Big(\frac{x}{\rho(x)}\Big)=N_{K/E_g}(\nu d).$$
Hence $N_{K/E_g}(x/(\nu\rho(x)))=N_{K/E_g}(d)$, so Theorem \ref{thm:norm all i0} again shows that then the code cannot be an MSRD code.
\\ $(iii)$ The surjectivity of $N_{K/E_g}:K^\times\to E_g^\times$ implies that
$$W_\rho=\{y^{1-p^a}\mid y\in E_g^\times\}=(E_g^\times)^{p^a-1}.$$
Since $E_g^\times$ is cyclic of order $q^g-1$, this subgroup has index ${\rm gcd}(p^a-1,q^g-1)$. If $a\geq1$, this index is at least $2$, since both integers are even; if $a=0$, the index is $q^g-1>1$. Thus $W_\rho\neq E_g^\times$.
\end{proof}

For $l=N-1$ the sets $N_{K/E_g}(D_{l,i_0}(h))$ are very small.

\begin{proposition}\label{prop:codegree one}
Assume Hypothesis \ref{hyp:h} and that $\mu=1$, i.e. that $\hat h_j(x)=x-\lambda_j$ with $\lambda_j\in N_{K/F}(K^\times)$ for all $j$, and
$$\hat h(x)=\prod_{j=1}^r(x-\lambda_j)=\sum_{j=0}^rc_jx^j.$$
Let $l=N-1=rn-1$, $i_0=nm_0+i_1$ with $0\leq i_1\leq n-1$. Let
$g={\rm gcd}(n,l-i_0)$ and $E_g={\rm Fix}(\sigma^g)$ as in Lemma \ref{le:fibres} and put $w=(n-1-i_1)/g$. Define
$$\varphi_{i_0}(x)=\sum_{j>m_0}c_jx^{j-m_0-1}\in F[x].$$
Then
$$N_{K/E_g}(D_{N-1,i_0}(h))\subset\{\lambda_j^w\varphi_{i_0}(\lambda_j)^{n/g}\,|\, 1\leq j\leq r\}.$$
In particular, $N_{K/E_g}(D_{N-1,i_0}(h))$ has at most $r$ elements.
\end{proposition}

\begin{proof}

Let $s(t)$ be a monic right divisor of $h(t)$ of degree $rn-1$, say $h(t)=(t-a)s(t)$.  Since $h$ lies in the center of $R$, $(t-a)s(t)(t-a)=h(t)(t-a)=(t-a)h(t)$, thus cancellation yields that $s(t)(t-a)=h(t)$, so that $t-a$ is also a right divisor of $h(t)$.

Let $k\geq 1$. Define $N^\sigma_k(a)=\sigma^{k-1}(a)\cdots\sigma(a)a$ and $Q_k(t)=\sum_{i=0}^{k-1}\sigma^{i+1}(a)\cdots\sigma^{k-1}(a)t^i$. Comparing coefficients, we have
 $$t^k=Q_k(t)(t-a)+N^\sigma_k(a)$$
 by induction on $k$.

  By Lemma \ref{le:CRT}$(ii)$, we know that
  $$\sum_{j=1}^r{\rm deg}({\rm gcrd}(t-a,h_j))={\rm deg}({\rm gcrd}(t-a,h))=1.$$
   Hence there exists some $j_0$ such that $t-a$ is a right divisor of $h_{j_0}(t)=t^n-\lambda_{j_0}$
 and therefore
$$N_{K/F}(a)=\lambda_{j_0},$$
since the remainder of $t^n-\lambda_{j_0}$ upon right division by $t-a$ is $N^\sigma_n(a)-\lambda_{j_0}=N_{K/F}(a)-\lambda_{j_0}$.

As $h(t)=\sum_{j=0}^{r} c_jt^{nj}=s(t)(t-a)$, the uniqueness of right division in $K[t;\sigma]$ yields
$$s(t)=\sum_{j\geq1}c_jQ_{nj}(t).$$
 We now compute $s_{i_0}$, using that we have  $i_0=nm_0+i_1$ by assumption. For $j>m_0$, the coefficient of $t^{i_0}$ in $Q_{nj}$ is
$$\prod_{i=i_0+1}^{nj-1}\sigma^i(a)
 =(\prod_{i=i_1+1}^{n-1}\sigma^i(a))N_{K/F}(a)^{j-m_0-1},$$
and it is zero for $j\leq m_0$. Hence
we obtain immediately that
$$s_{i_0}=\prod_{i=i_1+1}^{n-1}\sigma^i(a)\varphi_{i_0}(\lambda_{j_0}).$$
Put
$b=\prod_{i=i_1+1}^{n-1}\sigma^i(a).$
It remains only to compute $N_{K/E_g}(b)$. Since
$$g={\rm gcd}(n,l-i_0)={\rm gcd}(n,i_1+1)$$
and $n-1-i_1=gw$, we have
$b=\sigma^{i_1+1}(N_{gw}^\sigma(a)).$
The norm commutes with $\sigma$, and $N_{K/E_g}(a)\in E_g={\rm Fix}(\sigma^g)$. Therefore we get
$$
N_{K/E_g}(N_{gw}^\sigma(a))
 =\prod_{i=0}^{gw-1}\sigma^i(N_{K/E_g}(a))
 =\Big(\prod_{i=0}^{g-1}\sigma^i(N_{K/E_g}(a))\Big)^w
 =N_{K/F}(a)^w=\lambda_{j_0}^w \in F.
 $$
Since this lies in $F$, it is fixed under $\sigma^{i_1+1}$. Therefore we see that
$$N_{K/E_g}(b)=\lambda_{j_0}^w.$$
Finally, $\varphi_{i_0}(\lambda_{j_0})\in F$, whence
$$N_{K/E_g}(s_{i_0})
 =\lambda_{j_0}^w\varphi_{i_0}(\lambda_{j_0})^{n/g}.$$
Thus $N_{K/E_g}(D_{N-1,i_0}(h))\subset\{\lambda_j^w\varphi_{i_0}(\lambda_j)^{n/g}\,|\, 1\leq j\leq r\}.$
\end{proof}

\subsection{MDS codes in the Hamming metric}\label{subsec:MDS}

 Let us briefly consider the case that $\sigma=id$ that we excluded so far, i.e. $R=K[t]$. Let $F_0$ be a subfield of $K$ with $[K:F_0]<\infty$, let $\hat h_1,\dots,\hat h_r\in K[t]$ be pairwise distinct monic irreducible polynomials of degree $\mu$, put $E_j=K[t]/(\hat h_j)$. Then $E_j$ is a field extension of degree $\mu$ over $K$.

 Let $h=\hat h_1\cdots\hat h_r$. By the Chinese Remainder Theorem, we know that
$$K[t]/(h)\cong E_1\times\dots\times E_r,\quad a+(h)\mapsto (a+(\hat h_1),\dots,a+(\hat h_r)).$$
 If $K=\mathbb{F}_q$ is finite, then $E_j\cong\mathbb{F}_{q^\mu}$ for all $j\in \{1,\dots,r \}$.

For $c=(c_1,\dots,c_r)\in E_1\times\dots\times E_r$ the \emph{Hamming weight} ${\rm wt}_H(c)$ is the number of nonzero coefficients of $c=(c_1,\dots,c_r)$ (the sum-rank weight for blocks of size $k=1$).

For every $F_0$-linear code $\mathcal{C}\subset E_1\times\dots\times E_r$ with minimum distance $d$, the projection of $\mathcal{C}$ onto the first $r-d+1$ components is injective, since the difference of two codewords with the same image has Hamming weight at most $d-1$. Hence ${\rm dim}_{F_0}(\mathcal{C})\leq\mu[K:F_0](r-d+1)$.

\begin{definition}\label{def:MDS}
An $F_0$-linear code $\mathcal{C}\subset E_1\times\dots\times E_r$ with minimum Hamming distance $d$ is called an \emph{MDS code} if
$${\rm dim}_{F_0}(\mathcal{C})=\mu[K:F_0](r-d+1).$$
\end{definition}

Let $1\leq l<r$, $i_0\in\{0,\dots,l\mu-1\}$, $\nu\in K$ and $\rho:K\to K$ a bijective $F_0$-linear map. As before, let
$$P_{i_0,l}=\{d_0+d_1t+\dots+d_{l\mu-1}t^{l\mu-1}+\nu\rho(d_{i_0})t^{l\mu}\,|\, d_i\in K\},$$
let $\mathcal{C}_{i_0,l}(h)$ be the image of $P_{i_0,l}$ in $E_1\times\dots\times E_r$, and let $D_{l,i_0}(h)$ be the set of nonzero $i_0$th coefficients of the polynomials $\prod_{j\in J}\hat h_j$, where $J\subset\{1,\dots,r\}$ has $l$ elements.

\begin{theorem}\label{thm:MDS}
$(i)$ $\mathcal{C}_{i_0,l}(h)$ is an $F_0$-linear code of dimension ${\rm dim}_{F_0}(\mathcal{C}_{i_0,l}(h))=l\mu[K:F_0]$.
\\ $(ii)$ $\mathcal{C}_{i_0,l}(h)$ is an MDS code with minimum distance $r-l+1$ if and only if $P_{i_0,l}$ contains no polynomial of the form $c\prod_{j\in J}\hat h_j$ with $c\in K^\times$ and $|J|=l$. For $\nu\in K^\times$ this is equivalent to
$$x\nu^{-1}\rho(x)^{-1}\not\in D_{l,i_0}(h)\quad\text{for all } x\in K^\times.$$
\end{theorem}

\begin{proof}
Let $0\not=a(t)\in P_{i_0,l}$ and let $W=\{j\,|\, a(t)\in(\hat h_j)\}$ be the set of components of $a(t)+(h)$ that are zero. Since the $\hat h_j(t)$ are pairwise coprime by assumption, $\prod_{j\in W}\hat h_j$ divides $a$. As ${\rm deg}(a)\leq l\mu$, this gives $|W|\leq l$, so
$${\rm wt}_H(a(t)+(h))=r-|W|\geq r-l.$$
Moreover, $|W|=l$ holds if and only if $a(t)=c\prod_{j\in W}\hat h_j(t)$ with $c\in K^\times$.

$(i)$ Since $l<r$, the above shows that $a(t)+(h)\not=0$ for all $0\not=a(t)\in P_{i_0,l}$. Hence the $F_0$-linear map $P_{i_0,l}\to\mathcal{C}_{i_0,l}(h)$ is bijective, and ${\rm dim}_{F_0}(P_{i_0,l})=l\mu[K:F_0]$.
\\ $(ii)$ By $(i)$ and the Singleton bound, $d\leq r-l+1$. Hence $\mathcal{C}_{i_0,l}(h)$ is an MDS code with minimum distance $r-l+1$, if and only if no $0\not=a\in P_{i_0,l}$ has $|W|=l$, that is, if and only if $P_{i_0,l}$ contains no polynomial $c\prod_{j\in J}\hat h_j$ with $c\in K^\times$ and $|J|=l$.

Let $c\in K^\times$, $s(t)=\prod_{j\in J}\hat h_j(t)$ with $|J|=l$. The polynomial $cs(t)$ has $i_0$th coefficient $cs_{i_0}$, so $cs(t)\in P_{i_0,l}$ if and only if $c=\nu\rho(cs_{i_0})$. If this holds with $c\not=0$, then $s_{i_0}\not=0$, and $x=cs_{i_0}\in K^\times$ satisfies $s_{i_0}=x/(\nu\rho(x))$.

Conversely, if $s_{i_0}=x/(\nu\rho(x))$ for some $x\in K^\times$, then $c=\nu\rho(x)$ satisfies $cs_{i_0}=x$ and $c=\nu\rho(cs_{i_0})$.
\end{proof}

 For $\rho\in {\rm Aut}(K)$ we obtain the codes $S_{k,s}(\eta,\rho,T)$ of \cite[Section 5.2]{NeriSan2026}. For $\mu=1$ and $\rho=id$, the codes $\mathcal{C}_{i_0,l}(h)$ are the twisted Reed-Solomon codes of \cite{BPR}.

For $i_0=0$, the set $D_{l,0}(h)$ consists of the products $\prod_{j\in J}\hat h_j(0)$.
For $i_0=l\mu-1$ the set $D_{l,i_0}(h)$ is particularly easy to describe. Write
$$\hat h_j(t)=t^\mu+c_jt^{\mu-1}+\dots+\hat h_j(0).$$
The coefficient of $t^{l\mu-1}$ in $\prod_{j\in J}\hat h_j$ is $\sum_{j\in J}c_j$, so
$$D_{l,l\mu-1}(h)=\Big\{\sum_{j\in J}c_j\,|\, |J|=l\Big\}\setminus\{0\}.$$

\begin{corollary}\label{cor:MDS trace}
Let $U$ be an additive subgroup of $K$ such that $c_1,\dots,c_r\in U$, and let $\nu\in K^\times$ be such that $x\nu^{-1}\rho(x)^{-1}\not\in U$ for all $x\in K^\times$. Then $\mathcal{C}_{l\mu-1,l}(h)$ is an MDS code with minimum distance $r-l+1$ for all $1\leq l<r$. In particular:
\\ $(i)$ If $c_1=\dots=c_r=0$, then $\mathcal{C}_{l\mu-1,l}(h)$ is an MDS code for all $\nu\in K$ and all $\rho$.
\\ $(ii)$ If $\rho=id$ and $\nu^{-1}\not\in U$, then $\mathcal{C}_{l\mu-1,l}(h)$ is a $K$-linear MDS code.
\end{corollary}

\begin{proof}
 All sums $\sum_{j\in J}c_j$ lie in $U$, so $D_{l,l\mu-1}(h)\subset U$, and the assertion follows from Theorem \ref{thm:MDS}. In $(i)$ we have $U=\{0\}$ and $D_{l,l\mu-1}(h)=\emptyset$; for $\nu=0$ we see that $P_{i_0,l}$ contains no polynomial of degree $l\mu$ and the assertion follows from Theorem \ref{thm:MDS}$(ii)$. In $(ii)$, $x\nu^{-1}\rho(x)^{-1}=\nu^{-1}$, and $P_{i_0,l}$ is a $K$-vector space.
\end{proof}

\begin{example}
$(i)$ Let $K=\mathbb{Q}$ and $\hat h_j(t)=t^2-d_j$ with pairwise distinct $d_1,\dots,d_r\in\mathbb{Q}$ which are all not a square in $\mathbb{Q}$. Then $c_j=0$ for all $j$, and by Corollary \ref{cor:MDS trace}$(i)$, $\mathcal{C}_{2l-1,l}(h)\subset\mathbb{Q}(\sqrt{d_1})\times\dots\times\mathbb{Q}(\sqrt{d_r})$ is an MDS code for all $\nu\in\mathbb{Q}$ and all bijective $\mathbb{Q}$-linear maps $\rho$.
\\ $(ii)$ Let $K=\mathbb{F}_q$ with $q=p^e$, $e\geq 2$, let $\mu$ be a prime different from $p$, and let $U$ be an $\mathbb{F}_p$-subspace of $\mathbb{F}_q$ of dimension $e-1$. Take $\hat h_1(t),\dots,\hat h_r(t)\in \mathbb{F}_q[t]$ to be all the monic irreducible polynomials of degree $\mu$ with $c_j\in U$, and $\nu\in\mathbb{F}_q$ with $\nu^{-1}\not\in U$. The elements $\alpha\in\mathbb{F}_{q^\mu}$ with ${\rm Tr}_{\mathbb{F}_{q^\mu}/\mathbb{F}_q}(\alpha)\in U$ form a set of size $|U|q^{\mu-1}$, of which exactly $|U|$ lie in $\mathbb{F}_q$, since ${\rm Tr}(\alpha)=\mu\alpha$ for $\alpha\in\mathbb{F}_q$ and $\mu$ is invertible in $\mathbb{F}_p$. As $c_j=-{\rm Tr}(\alpha)$ for every root $\alpha$ of $\hat h_j$, we get
$$r=\frac{|U|(q^{\mu-1}-1)}{\mu}=\frac{q^\mu-q}{p\mu}.$$
By Corollary \ref{cor:MDS trace}$(ii)$, we know that $\mathcal{C}_{l\mu-1,l}(h)$ with $\rho=id$ is an $\mathbb{F}_q$-linear MDS code over $\mathbb{F}_{q^\mu}$ of length $(q^\mu-q)/(p\mu)$, dimension $l\mu$ over $\mathbb{F}_q$, and minimum distance $r-l+1$, for all $1\leq l<r$.
\end{example}

\section{MSRD codes over fields with a discrete valuation}\label{subsec:valued}

Let $F$ be a field with a discrete valuation
 and let $\mathcal{O}_F$ be the discrete valuation ring of $F$, with uniformizer $\pi$. Suppose that $\pi$ is inert in $K$, i.e. that the integral closure $\mathcal{O}$ of $\mathcal{O}_F$ in $K$ is a discrete valuation ring with maximal ideal $\pi\mathcal{O}$.

Let $v$ be the valuation of $K$ belonging to $\mathcal{O}$, with $v(\pi)=1$, and let $\overline{K}=\mathcal{O}/\pi\mathcal{O}$ be the residue field. Since  $\sigma(\mathcal{O})\subset \mathcal{O}$, $\sigma$ canonically induces an automorphism $\overline{\sigma}$ of $\overline{K}$. Thus $\mathcal{O}[t;\sigma]$ is a subring of $R$, and reduction modulo $\pi$ gives a canonical ring homomorphism $\mathcal{O}[t;\sigma]\to \overline{K}[t;\overline{\sigma}]$, $ \sum_{i=0}^s a_it^i\mapsto \sum_{i=0}^s \overline{a_i}t^i$.

We first assume that $h\in\mathcal{O}[t;\sigma]$  and apply Gauss' Lemma.

\begin{lemma}\label{le:Gauss}
Let $h(t)\in\mathcal{O}[t;\sigma]$ be monic. Then every monic right divisor of $h(t)$ in $R$ also lies in $\mathcal{O}[t;\sigma]$.
\end{lemma}

\begin{proof}
Let $s(t)\in R$ be a monic right divisor of $h(t)$, say $h(t)=q(t)s(t)$ with $q(t)\in R$. Comparing leading coefficients shows that $q(t)$ is monic . Let $k\geq 0$ and $j\geq 0$ be minimal such that $\pi^ks(t)\in\mathcal{O}[t;\sigma]$ and $\pi^jq(t)\in\mathcal{O}[t;\sigma]$. Then the reductions of $\pi^ks(t)$ and $\pi^jq(t)$ modulo $\pi$ are nonzero: for $k=0$, this holds since $s(t)$ is monic, and for $k>0$, by the minimality of $k$ some coefficient of $\pi^ks$ is a unit in $\mathcal{O}$; the same applies to $q(t)$. Since $\pi$ is central in $R$, we have
$$\pi^{j+k}h(t)=(\pi^jq(t))(\pi^ks(t)).$$
If $j+k>0$, the left-hand side reduces to zero modulo $\pi$, while the right-hand side reduces to the product of two nonzero elements of $\overline{K}[t;\overline{\sigma}]$, which is nonzero, since $\overline{K}[t;\overline{\sigma}]$ has no zero divisors. Hence $j=k=0$, i.e. $s(t)\in\mathcal{O}[t;\sigma]$.
\end{proof}

We can now construct infinitely many MSRD codes, assuming that $\hat h_1,\dots,\hat h_r\in\mathcal{O}_F[x]$ and $\nu\in K^\times$ with $v(\nu)>0$.

\begin{theorem}\label{thm:valued}
Assume Hypothesis \ref{hyp:h} with $\hat h_1,\dots,\hat h_r\in\mathcal{O}_F[x]$, and that $h$ has blocks of equal size. Let $\rho:K\to K$ be a bijective $F'$-linear map with $\pi\in F'$, such that $\rho(\mathcal{O})\subset\mathcal{O}$ and such that the canonically induced map $\overline{\rho}:\overline{K}\to\overline{K}$ is injective. Let $\nu\in K^\times$ with $v(\nu)>0$. Then for all $1\leq l<N$ and all $i_0\in\{0,\dots,l\mu-1\}$, $\mathcal{C}_{i_0,l}(h)$ is an MSRD code with minimum distance $N-l+1$.
\end{theorem}

\begin{proof}
Suppose that $\mathcal{C}_{i_0,l}(h)$ is not an MSRD code with minimum distance $N-l+1$. Then by Theorem \ref{thm:MSRD}$(ii)$, there is some $x\in K^\times$ and a monic right divisor $s$ of $h(t)$ of degree $l\mu$ with $s_{i_0}=x/(\nu\rho(x))$. Since $h\in\mathcal{O}[t;\sigma]$ is monic, $s\in\mathcal{O}[t;\sigma]$ by Lemma \ref{le:Gauss}, so $v(s_{i_0})\geq 0$.

On the other hand, write $x=\pi^au$ with $a\in\mathbb{Z}$ and $u\in\mathcal{O}^\times$. Since $\rho$ is $F'$-linear and $\pi\in F'$, we have $\rho(x)=\pi^a\rho(u)$. Here $\rho(u)\in\mathcal{O}$ and $\rho(u)+\pi\mathcal{O}=\overline{\rho}(u+\pi\mathcal{O})\not=0$, as $\overline{\rho}$ is injective. Hence $\rho(u)\in\mathcal{O}^\times$ and $v(\rho(x))=a=v(x)$. Thus
$$v(s_{i_0})=v(x)-v(\nu)-v(\rho(x))=-v(\nu)<0,$$
a contradiction.
\end{proof}

Note that the above assumptions on $\rho$ hold for all maps $\rho=\sum_{j}b_j\sigma^j$ with $b_j\in\mathcal{O}$ for which $\overline{\rho}=\sum_j\overline{b_j}\overline{\sigma}^j$ is injective.
 In particular, they hold when $\rho=id$ and when $\rho=\sigma^j$.

 As a consequence from Theorem \ref{thm:valued} we obtain:

\begin{corollary}
When $f$ is irreducible, $h\in\mathcal{O}[t;\sigma]$, and $\rho,\nu$ are as above, then
 for $r=1$ and $l=1$, $\mathbb{S}_f(K,i_0,\nu,\rho)$ is a division algebra for all possible choices of $i_0$.
 \end{corollary}

 When $F$ is a finite field then  we do not have any general approach yet to check the condition of Theorem \ref{thm:MSRD}$(ii)$ for $i_0\not=0$.

\section{Examples of new MSRD codes over $\mathbb Q$}\label{subsec:examples}

Let $F=\mathbb{Q}$. We present three examples of $\mathbb Q$-linear MSRD codes $\mathcal{C}_a,\mathcal{C}_b \subset M_6(\mathbb{Q})\times M_6(\mathbb{Q})$ and $\mathcal{C}_c \subset M_4(\mathbb{Q})\times M_4(\mathbb{Q})$ that are not equivalent to any of the codes $S_{6,1,5}(\eta',\rho',\mathbf{F}')$ or $D_{6,1,5}(\gamma,\mathbf{F}')$, respectively $S_{4,1,3}(\eta',\rho',\mathbf{F}')$ or $D_{4,1,3}(\gamma,\mathbf{F}')$, presented in \cite[Definitions 4.5 and 4.8]{NeriSan2026} in $M_6(\mathbb{Q})\times M_6(\mathbb{Q})$, respectively $M_4(\mathbb{Q})\times M_4(\mathbb{Q})$.

\begin{example}\label{ex:Q7}
Let  $K=\mathbb{Q}(\zeta)$ with $\zeta$ a primitive $7$th root of unity,  $\sigma(\zeta)=\zeta^3$.
Then ${\rm Gal}(K/\mathbb{Q})=\langle\sigma\rangle$ has order $n=6$, and $\tau=\sigma^3$ is complex conjugation. Moreover, we have that $E={\rm Fix}(\tau)=\mathbb{Q}(\eta)$ with $\eta=\zeta+\zeta^{-1}$ is the real cubic subfield of $K$.

Let $\hat h_1(x)=x-1$ and $\hat h_2(x)=x-7$, so that
$$h(t)=(t^6-1)(t^6-7).$$
Since $N_{K/\mathbb{Q}}(1)=1$ and $N_{K/\mathbb{Q}}(1-\zeta)=\Phi_7(1)=7$,  $t-1$ and $t-(1-\zeta)$ are right divisors of $t^6-1$ and $t^6-7$, respectively. Thus $\mu=m_1=m_2=1$, $k_1=k_2=6$, $B_1=B_2=\mathbb{Q}$, and we have $N=12$ and
$$R/Rh\cong M_6(\mathbb{Q})\times M_6(\mathbb{Q}).$$
Let $\mathcal{O}_F=\mathbb{Z}_{(3)}$ and $\pi=3$.
Since $3$ is inert in $K$, we know that $\mathcal{O}=\mathbb{Z}_{(3)}[\zeta]$, and $\overline{K}=\mathbb{F}_{3^6}$. The induced automorphism $\overline{\sigma}$ satisfies that $\overline{\sigma}(\overline{\zeta})=\overline{\zeta}^3$, so $\overline{\sigma}(y)=y^3$ and $\overline{\tau}(y)=y^{27}$ for all $y\in\overline{K}$.

Let $l=5$ and $\nu=3$. Then $l\mu=5\geq 3$ and $2l\leq N$.

$(i)$ Let $i_0=0$ and $\rho(x)=x+\eta\tau(x)$. This map is $E$-linear, so $F'=E$ and $F_0=\mathbb{Q}$. We have $\rho(\mathcal{O})\subset\mathcal{O}$ and $\overline{\rho}(y)=y+\overline{\eta}y^{27}$. If $\overline{\rho}(y)=0$ with $y\not=0$, then $y^{26}=-\overline{\eta}^{-1}$. The order of $y^{26}$ divides $28$, while $-\overline{\eta}^{-1}\in\mathbb{F}_{27}^\times$ has order dividing $26$; hence $-\overline{\eta}^{-1}=\pm 1$ and $\overline{\eta}\in\mathbb{F}_3$. But $\eta$ is a root of $x^3+x^2-2x-1$, which has no root modulo $3$. So $\overline{\rho}$ is injective, and $\rho$ is bijective (as $v(\rho(x))=v(x)$ for all $x\not=0$, see the proof of Theorem \ref{thm:valued}). By Theorem \ref{thm:valued},
$$\mathcal{C}_a=\{d_0+d_1t+d_2t^2+d_3t^3+d_4t^4+3\rho(d_0)t^5+Rh\,|\, d_i\in K\}$$
is a $\mathbb{Q}$-linear MSRD code in $M_6(\mathbb{Q})\times M_6(\mathbb{Q})$ of dimension $30$ with minimum distance $8$. By Theorem \ref{thm:idealisers}, we get
$$I_l(\mathcal{C}_a)\cong\{c\in K\,|\, \eta\tau(c)\tau(d)=c\eta\tau(d) \text{ for all } d\}=E.$$ Moreover, $c\in I_r(\mathcal{C}_a)$ if and only if
$$d(c-\sigma^5(c))+\eta\tau(d)(\tau(c)-\sigma^5(c))=0\quad\text{for all } d\in K.$$
Since $id$ and $\tau$ are linearly independent over $K$ (Dedekind's Lemma), this holds if and only if $c=\sigma^5(c)=\tau(c)$, i.e. $c\in{\rm Fix}(\sigma)=\mathbb{Q}$. So $I_l(\mathcal{C}_a)\cong E$ and $I_r(\mathcal{C}_a)\cong\mathbb{Q}$ have degrees $3$ and $1$ over $\mathbb{Q}$.

$(ii)$ Let $i_0=2$ and $\rho=id$. By Theorem \ref{thm:valued}, we have that
$$\mathcal{C}_b=\{d_0+d_1t+d_2t^2+d_3t^3+d_4t^4+3d_2t^5+Rh\,|\, d_i\in K\}$$
is a $\mathbb{Q}$-linear MSRD code in $M_6(\mathbb{Q})\times M_6(\mathbb{Q})$ of dimension $30$ with minimum distance $8$. By Theorem \ref{thm:idealisers}, $I_l(\mathcal{C}_b)\cong K$ and $I_r(\mathcal{C}_b)\cong{\rm Fix}(\sigma^{2-5})={\rm Fix}(\sigma^3)=E$, of degrees $6$ and $3$.
\end{example}

\begin{proposition}\label{prop:new codes}
The codes $\mathcal{C}_a$ and $\mathcal{C}_b$ of Example \ref{ex:Q7} are not equivalent to any of the codes of type $S_{6,1,5}(\eta',\rho',\mathbf{F}')$ or $D_{6,1,5}(\gamma,\mathbf{F}')$ of \cite[Definitions 4.5 and 4.8]{NeriSan2026} in $M_6(\mathbb{Q})\times M_6(\mathbb{Q})$, for any cyclic extension $L/\mathbb{Q}$ of degree $6$ used to construct them.
\end{proposition}

\begin{proof}
Let $R_L=L[t;\sigma_L]$ with  ${\rm Gal}(L/\mathbb{Q})=\langle\sigma_L\rangle$.
The codes  have dimension $30$ over $\mathbb{Q}$, so $l=5$, and they ``live'' in $R_L/R_Lh'$, where $h'$ is a product of two central polynomials of degree $6$ with linear right divisors.

For $S_{6,1,5}(\eta',\rho',\mathbf{F}')$ with $\eta'\not=0$ we have $\rho'=\sigma_L^a$ for some $a\in\{0,\dots,5\}$, and Theorem \ref{thm:idealisers} with $i_0=0$ gives idealisers ${\rm Fix}(\sigma_L^a)$ and ${\rm Fix}(\sigma_L^{a-5})$, of degrees $({\rm gcd}(6,a),{\rm gcd}(6,a-5))\in\{(6,1),(1,2),(2,3),(3,2),(2,1),(1,6)\}$.

For $\eta'=0$, the code consists of all $g+Rh'$ with ${\rm deg}(g)<5$; it contains $1$ and $t^j$ for $j\leq 4$, and the argument of Theorem \ref{thm:idealisers} shows that both idealisers are $L$, of degree $6$. By Lemma \ref{le:idealisers D}, the codes $D_{6,1,5}(\gamma,\mathbf{F}')$ have both idealisers of degree $3$.
The codes $\mathcal{C}_a$ and $\mathcal{C}_b$ have idealisers of degrees $\{3,1\}$ and $\{6,3\}$, respectively, which do not occur in this list (not even with the two entries interchanged).
\end{proof}

\begin{example}\label{ex:Q5}
Let  $K=\mathbb{Q}(\zeta)$ with $\zeta$ a primitive $5$th root of unity, that means $n=4$, and ${\rm Gal}(K/\mathbb{Q})=\langle\sigma\rangle$ with  $\sigma(\zeta)=\zeta^2$.
Let
$$h(t)=(t^4-1)(t^4-5).$$
Since $N_{K/\mathbb{Q}}(1)=1$ and $N_{K/\mathbb{Q}}(1-\zeta)=\Phi_5(1)=5$, the polynomials $t-1$ and $t-(1-\zeta)$ are right divisors of $t^4-1$ and $t^4-5$. Thus $\mu=1$, $k=4$, $B_1=B_2=\mathbb{Q}$, $N=8$ and we have
$$R/Rh\cong M_4(\mathbb{Q})\times M_4(\mathbb{Q}).$$
Let $\mathcal{O}_F=\mathbb{Z}_{(3)}$ and $\pi=3$. Since $3$ has order $4$ modulo $5$, the prime $3$ is inert in $K$, and we get $\mathcal{O}=\mathbb{Z}_{(3)}[\zeta]$ and $\overline{K}=\mathbb{F}_{81}$. Put
$$i_0=0,\quad l=3,\quad \nu=3,\quad \rho(x)=x+(1-\zeta)\sigma(x).$$
The map $\rho$ is clearly $\mathbb{Q}$-linear, so $F'=F_0=\mathbb{Q}$, and $\rho$ is also not of the form $u\tau$ for some $u\in K^\times$ and $\tau\in{\rm Aut}(K)$: otherwise $u=\rho(1)=2-\zeta$, and $\rho(\zeta)=\zeta+\zeta^2-\zeta^3$ would equal $(2-\zeta)\zeta^j$ for some $j\in\{1,2,3,4\}$, which is not the case, we simply can compare coefficients with respect to the basis $1,\zeta,\zeta^2,\zeta^3$ to see this.

The assumptions of Theorem \ref{thm:valued} hold: Clearly $\rho(\mathcal{O})\subset\mathcal{O}$, and $\overline{\rho}(y)=y+\overline{b}\overline{\sigma}(y)$ with $b=1-\zeta$.

Suppose that $\overline{\rho}(y)=0$ for some $y\not=0$. Since we have ${\rm Gal}(\mathbb{F}_{81}/\mathbb{F}_3)=\langle \overline{\sigma}\rangle$, we have $\overline{\sigma}(y)=y^{3^j}$ for some integer $j$, so $-\overline{b}^{-1}=y^{3^j-1}$ is a square in $\mathbb{F}_{81}$.

As $-1$ is a square in $\mathbb{F}_9\subset\mathbb{F}_{81}$, also $\overline{b}$ is a square, hence $\overline{b}^{40}=1$. But $\overline{b}^{40}=N_{\mathbb{F}_{81}/\mathbb{F}_3}(\overline{b})$ is the reduction of $N_{K/\mathbb{Q}}(1-\zeta)=5$ modulo $3$, i.e. $\overline{b}^{40}=2=-1$, a contradiction. So $\overline{\rho}$ is injective.

By Theorem \ref{thm:valued}, we know that
$$\mathcal{C}_c=\{d_0+d_1t+d_2t^2+3\rho(d_0)t^3+Rh\,|\, d_0,d_1,d_2\in K\}$$
is a $\mathbb{Q}$-linear MSRD code in $M_4(\mathbb{Q})\times M_4(\mathbb{Q})$ of dimension $12$ with minimum distance $6$.

Let us compute the idealisers. Since $l\mu=3$ and $2l\leq N$, Theorem \ref{thm:idealisers} applies.

We have $\rho(cd)=c\rho(d)$ for all $d$ if and only if $(1-\zeta)\sigma(c)\sigma(d)=c(1-\zeta)\sigma(d)$ for all $d$, i.e. if and only if $c\in{\rm Fix}(\sigma)=\mathbb{Q}$. Moreover, $c\in I_r(\mathcal{C}_c)$ if and only if
$$d(c-\sigma^3(c))+(1-\zeta)\sigma(d)(\sigma(c)-\sigma^3(c))=0\quad\text{for all } d\in K,$$
which by Dedekind's Lemma means $c=\sigma^3(c)=\sigma(c)$, i.e. $c\in\mathbb{Q}$. Hence
$$I_l(\mathcal{C}_c)\cong I_r(\mathcal{C}_c)\cong\mathbb{Q}.$$
\end{example}

\begin{proposition}\label{prop:new code Q5}
The code $\mathcal{C}_c$ of Example \ref{ex:Q5} is not equivalent to any of the codes $S_{4,1,3}(\eta',\rho',\mathbf{F}')$ or $D_{4,1,3}(\gamma,\mathbf{F}')$ of \cite[Definitions 4.5 and 4.8]{NeriSan2026} in $M_4(\mathbb{Q})\times M_4(\mathbb{Q})$, for any cyclic extension $L/\mathbb{Q}$ of degree $4$ used to construct them.
\end{proposition}

\begin{proof}
We argue as in the proof of Proposition \ref{prop:new codes}.

For $\eta'\not=0$ and $\rho'=\sigma_L^a$, the idealisers of $S_{4,1,3}(\eta',\rho',\mathbf{F}')$ are ${\rm Fix}(\sigma_L^a)$ and ${\rm Fix}(\sigma_L^{a-3})$, of degrees $({\rm gcd}(4,a),{\rm gcd}(4,a-3))\in\{(4,1),(1,2),(2,1),(1,4)\}$. For $\eta'=0$ both idealisers have degree $4$, and for $D_{4,1,3}(\gamma,\mathbf{F}')$ both have degree $2$ by Lemma \ref{le:idealisers D}. The pair $(1,1)$ does not occur.
\end{proof}

\begin{remark}
In Example \ref{ex:Q5}, both idealisers are as small as possible. For $i_0=0$ and $\rho\in{\rm Aut}(K)$ this cannot happen when $l\mu$ is odd and $n=4$, since then either  ${\rm Fix}(\rho)$ or ${\rm Fix}(\rho\sigma^{-l\mu})$ contains a subfield of degree at least $2$. Example
\ref{ex:Q7}$(i)$ is a second example with $i_0=0$ and $\rho$ not an automorphism.
\end{remark}

\begin{remark}
In the same way, Theorem \ref{thm:valued} yields MSRD codes for all $i_0$ and many bijective linear maps $\rho$ over number fields and other fields with a discrete valuation.
Theorem \ref{thm:idealisers} can be used to distinguish them from the codes of \cite{NeriSan2026}.
\end{remark}

\section{MSRD codes over finite fields}

 In this section let $F=\mathbb{F}_q$ and $K=\mathbb F_{q^n}$. Recall that $r$ is the number of pairwise distinct monic irreducible polynomials $\hat h_1(x),\dots,\hat h_r(x)\in F[x]$.  We first show that  MSRD codes $\mathcal{C}_{i_0,l}(h)$ with $i_0\not=0$  exist over $F$.

\begin{corollary}\label{cor:finite codegree one}
Let $K=\mathbb{F}_{q^n}$, $F=\mathbb{F}_q$ and  $q>r+1$, $\mu=1$ and $\rho=id$. Then for every $i_0\in\{0,\dots,rn-2\}$ there is $\nu\in K^\times$ such that $\mathcal{C}_{i_0,N-1}(h)$ is an MSRD code with minimum distance $2$.
\end{corollary}

\begin{proof}
 Since $\rho=id$, we get $x/(\nu\rho(x))=\nu^{-1}$, so by Theorem \ref{thm:norm all i0} we need $N_{K/E_g}(\nu)^{-1}\not\in N_{K/E_g}(D_{N-1,i_0}(h))$ if we want that $\mathcal{C}_{i_0,N-1}(h)$ is an MSRD code. Since $N_{K/E_g}$ is surjective and $|E_g^\times|=q^g-1\geq q-1>r$, this is possible by Proposition \ref{prop:codegree one}.
\end{proof}

 Whether the codes of Corollary \ref{cor:finite codegree one} are new is not clear: as $l>N/2$, Theorem \ref{thm:idealisers} does not apply.

 When $q$ is odd, $n=2$ and $\mu=1$,
 and $\hat h_j(x)=x-\lambda_j$ with pairwise distinct $\lambda_1,\dots,\lambda_r\in F^\times$, we can determine  when $\mathcal{C}_{1,2}(h)$ is an MSRD code.
 We have
$$h(t)=\prod_{j=1}^r(t^2-\lambda_j),$$
$\mu=1$, $k=2$ and $N=2r$.

 We will use the following.

\begin{lemma}\label{le:traces}
Let $K=\mathbb{F}_{q^2}$, $F=\mathbb{F}_q$ and $q$ odd.
Let $c\in F^\times$ and $\beta\in F$. There exists $z\in K$ with $N_{K/F}(z)=c$ and ${\rm Tr}_{K/F}(z)=\beta$ if and only if $\beta^2-4c$ is zero or not a square in $F$.
\end{lemma}

\begin{proof}
If such $z$ exists, it is a root of $X^2-\beta X+c$. If $z\not\in F$, this polynomial is irreducible over $F$, so $\beta^2-4c$ is not a square. If $z\in F$, then $c=z^2$ and $\beta=2z$, so $\beta^2-4c=0$.

Conversely, if $\beta^2-4c$ is not a square, every root $z\in K$ of the irreducible polynomial $X^2-\beta X+c$ has norm $c$ and trace $\beta$, and if $\beta^2=4c$, then $z=\beta/2$ has norm $c$ and trace $\beta$.
\end{proof}

\begin{proposition}\label{prop:n2}
Let $l=2$, $i_0=1$, $\rho=id$ and $\nu\in K^\times$, and put $u=N_{K/F}(\nu)$. Then $\mathcal{C}_{1,2}(h)$ is an MSRD code with minimum distance $2r-1$ if and only if
$$1-2(\lambda_i+\lambda_j)u+(\lambda_i-\lambda_j)^2u^2$$
is a nonzero square in $F$ for all $1\leq i<j\leq r$.
\end{proposition}

\begin{proof}
By Theorem \ref{thm:MSRD}$(ii)$, we know that $\mathcal{C}_{1,2}(h)$ is an MSRD  code with minimum distance $N-l+1=2r-1$, if and only if
 $x\nu^{-1}x^{-1}=\nu^{-1}\not\in D_{l,i_0}(h)$ for all  $x\in K^\times,$ if and only if
  no monic right divisor $s(t)=t^2+c_1t+c_0$ of $h(t)$ has $c_1=\nu^{-1}$.

Let $s(t)=t^2+c_1t+c_0$ be a monic right divisor of $h(t)$. By Lemma \ref{le:CRT}$(ii)$, either $s(t)=h_j(t)$ for some $j$, in which case $c_1=0$, or there are $i\ne j$ and $a,b\in K$ with
$$
N_{K/F}(a)=\lambda_i,\qquad N_{K/F}(b)=\lambda_j,
$$
such that $t-a$ and $t-b$ right divide $s(t)$. In the latter case, the remainders of $s(t)$ upon right division by $t-a$ and $t-b$ are $\sigma(a)a+c_1a+c_0$ and $\sigma(b)b+c_1b+c_0$ (see the proof of Proposition \ref{prop:codegree one}), where $\sigma(a)a=N_{K/F}(a)$ and $\sigma(b)b=N_{K/F}(b)$, so
$\lambda_i+c_1a+c_0=\lambda_j+c_1b+c_0=0,
$
and hence
$$
c_1(a-b)=\lambda_j-\lambda_i.
$$
Conversely, the least common left multiple of $t-a$ and $t-b$ gives such a monic right divisor of $h(t)$.

Thus $\nu^{-1}\in D_{2,1}(h)$ if and only if there exist $i\ne j$, and  $a,b\in K$ with $N_{K/F}(a)=\lambda_i,$ and $ N_{K/F}(b)=\lambda_j $ and
$
a-b=(\lambda_j-\lambda_i)\nu.
$
Put
$
D=\lambda_i-\lambda_j. $
Writing $b=a-(\lambda_j-\lambda_i)\nu$, this is equivalent to
$$
N_{K/F}(a)=\lambda_i,\qquad N_{K/F}(a-(\lambda_j-\lambda_i)\nu)=\lambda_j.
$$
Since
$$
N_{K/F}(a-(\lambda_j-\lambda_i)\nu)
 =N_{K/F}(a)-{\rm Tr}_{K/F}(a\sigma((\lambda_j-\lambda_i)\nu))+N_{K/F}((\lambda_j-\lambda_i)\nu),
$$
and $N_{K/F}((\lambda_j-\lambda_i)\nu)=D^2u$, this is equivalent, after putting $z=a\sigma((\lambda_j-\lambda_i)\nu)$, to
$$
N_{K/F}(z)=\lambda_iD^2u,\qquad
{\rm Tr}_{K/F}(z)=D+D^2u.
$$
By Lemma \ref{le:traces}, the existence of such an element $z=a\sigma((\lambda_j-\lambda_i)\nu)\in K$ is equivalent to
$$
(D+D^2u)^2-4\lambda_iD^2u
$$
being zero or not in $F^{\times 2}$. We compute
$$
(D+D^2u)^2-4\lambda_iD^2u
=
D^2(1-2(\lambda_i+\lambda_j)u
       +(\lambda_i-\lambda_j)^2u^2).
$$
Since $D^2\in F^{\times 2}$, we know that $\nu^{-1}\notin D_{2,1}(h)$ precisely when
$$
1-2(\lambda_i+\lambda_j)u
+(\lambda_i-\lambda_j)^2u^2\in F^{\times 2}$$
 for every $i\ne j$.
\end{proof}

\begin{corollary}\label{cor:n2}
Let $l=2$, $i_0=1$, $\nu\in K^\times$, and $\rho=id$ or $\rho=\sigma$.
Let $r=2$. Then $\mathcal{C}_{1,2}(h)\subset M_2(\mathbb{F}_q)\times M_2(\mathbb{F}_q)$ has dimension $4$ over $\mathbb{F}_q$, and it is an MSRD code with minimum distance $3$ for exactly $(q-5)/2$ values of $N_{K/F}(\nu)\in F^\times$ if $\lambda_1\lambda_2$ is a square in $F$, and for exactly $(q-3)/2$ values otherwise.

In particular, such MSRD codes exist for all $q\geq 7$, and for $q=5$ if $\lambda_1\lambda_2$ is not a square.
\end{corollary}

\begin{proof}
 The dimension is $l\mu[K:F]=4$ by Theorem \ref{thm:MSRD}$(i)$, and $N-l+1=3$.

First let $\rho=id$. Put $u=N_{K/F}(\nu)$ and $D=\lambda_1-\lambda_2\not=0$. By Proposition \ref{prop:n2}, $\mathcal{C}_{1,2}(h)$ is an MSRD code if and only if
$$\Delta(u)=1-2(\lambda_1+\lambda_2)u+D^2u^2\in F^{\times 2}.$$
 Completing the square and using $D^2-(\lambda_1+\lambda_2)^2=-4\lambda_1\lambda_2$, we get
$\Delta(u)=v^2-\delta,$ where $$v=Du-\frac{\lambda_1+\lambda_2}{D}, \quad \delta=\frac{4\lambda_1\lambda_2}{D^2}\not=0.$$
Since $F\to F$, $u\mapsto v$ is a bijection, we count the $v\in F$ for which $v^2-\delta \in F^{\times 2}$. The equation $w^2=v^2-\delta$, i.e. $(v-w)(v+w)=\delta$, has exactly $q-1$ solutions $(v,w)\in F^2$, one for each value $v-w\in F^\times$, as $q$ is odd.

If $S$ denotes the number of $v$ for which $v^2-\delta$ is a nonzero square and $Z$ the number satisfying $v^2=\delta$, then
$$
2S+Z=q-1.
$$
Now $Z=2$ if $\delta$ is a square and $Z=0$ otherwise. Since $\delta$ is a square exactly when $\lambda_1\lambda_2$ is a square,
$$
S=
\begin{cases}
(q-3)/2,& \lambda_1\lambda_2\text{ is a square},\\
(q-1)/2,& \lambda_1\lambda_2\text{ is not a square}.
\end{cases}
$$
The value $u=0$ is counted in each case, since $\Delta(0)=1$, but $u=N_{K/F}(\nu)$ must lie in $F^\times$. Hence the required numbers are
$$
\frac{q-5}{2}
\text{ respectively, }
\frac{q-3}{2}.
$$
Every nonzero $u$ occurs because $N_{K/F}:K^\times\to F^\times$ is surjective.

Finally suppose $\rho=\sigma$. Since $g=\gcd(2,1)=1$, Hilbert's Theorem 90 gives
$$
\{x\nu^{-1}\sigma(x)^{-1}:x\in K^\times\}
=\nu^{-1}\ker(N_{K/F}).
$$
By Lemma \ref{le:fibres}, $D_{2,1}(h)$ is a union of cosets of $\ker(N_{K/F})$. Hence we have $\nu^{-1}{\rm ker}(N_{K/F})\cap D_{2,1}(h)\not=\emptyset$, if and only if $\nu^{-1}\in D_{2,1}(h)$.
By Theorem \ref{thm:MSRD}$(ii)$, $\mathcal{C}_{1,2}(h)$ is therefore an MSRD code for $\rho=\sigma$ if and only if  $\mathcal{C}_{1,2}(h)$ is an MSRD code for  $\rho=id$, and the count is the same.

The final existence assertions follow immediately.
\end{proof}

Since $l\mu=2$, Theorem \ref{thm:idealisers} does not apply, and we do not know whether these codes are new.

We finish with an example of an $\mathbb{F}_{11}$-linear MSRD code.

\begin{example}\label{ex:F121}
Let $q=11$, $F=\mathbb{F}_{11}$, $K=\mathbb{F}_{121}$, $n=2$, and choose
$$h(t)=(t^2-1)(t^2-2)(t^2-8),$$
so that $r=3$, $\mu=1$, $k=2$, $N=6$ and $$R/Rh\cong M_2(\mathbb{F}_{11})\times M_2(\mathbb{F}_{11})\times M_2(\mathbb{F}_{11}).$$
Let $l=2$, $i_0=1$, $\rho=id$, and choose $\nu\in K^\times$ with $N_{K/F}(\nu)=3$.

We check the criterion of Proposition \ref{prop:n2} with $u=3$. The nonzero squares in $\mathbb{F}_{11}$ are $1,3,4,5,9$. For $(\lambda_i,\lambda_j)=(1,2)$ we get $1-18+9=-8=3$, for $(1,8)$ we get $1-54+441=388=3$, and for $(2,8)$ we get $1-60+324=265=1$ in $\mathbb{F}_{11}$. All three values are nonzero squares, so $\mathcal{C}_{1,2}(h)$ is an MSRD code with minimum distance $5$.
\end{example}

Lemma \ref{le:idealisers D} does not apply here either, since $l\mu=2$. Therefore we must compute the idealisers.

\begin{lemma}\label{le:idealisers n2}
Let $F=\mathbb{F}_q$ with $q$ odd, $n=2$, $\hat h_j(x)=x-\lambda_j$ with pairwise distinct $\lambda_1,\dots,\lambda_r\in F^\times$, and $r\geq 3$, so that $h(t)=\prod_{j=1}^r(t^2-\lambda_j)$ has degree $2r>4$. Let $l=2$ and $\nu\in K^\times$.
\\ $(i)$ For $i_0=1$ and $\rho=id$, we have $I_l(\mathcal{C}_{1,2}(h))\cong K$ and $I_r(\mathcal{C}_{1,2}(h))\cong F$.
\\ $(ii)$ For $i_0=0$ and $\rho\in{\rm Aut}(K)$, we have $I_l(\mathcal{C}_{0,2}(h))\cong I_r(\mathcal{C}_{0,2}(h))\cong{\rm Fix}(\rho)$.
\\ $(iii)$ For $\nu=0$, both idealisers of $\mathcal{C}_{0,2}(h)=\{d_0+d_1t+Rh| d_0,d_1\in K\}$ are isomorphic to $K$.
\\ $(iv)$ For $\gamma\in K^\times$, both idealisers of $\mathcal{D}_2(h)=\{a_0'+a_1t+\gamma a_0''t^2+Rh| a_1\in K,\ a_0',a_0''\in F\}$ are isomorphic to $F$.
\end{lemma}

\begin{proof}
As in the proof of Theorem \ref{thm:idealisers}, we identify each element of $R/Rh$ with its representative of degree less than $2r$. All products below have degree at most $4<2r$, so they are equal to their representatives. We use that $\sigma^2=id$.
\\ $(i)$ Here $\mathcal{C}=\{d_0+d_1t+\nu d_1t^2\}$ contains $1$ and $w=t+\nu t^2$. Let $g\in I_l(\mathcal{C})$. Then $g=g1\in\mathcal{C}$, so $g=g_0+g_1t+\nu g_1t^2$, and
$$gw=g_0t+(g_0\nu+g_1)t^2+(g_1\sigma(\nu)+\nu g_1)t^3+\nu^2g_1t^4\in\mathcal{C}$$
has degree at most $2$, so $g_1=0$ and $g=g_0\in K$. Conversely, $c(d_0+d_1t+\nu d_1t^2)=cd_0+cd_1t+\nu cd_1t^2\in\mathcal{C}$ for all $c\in K$. Similarly, for $g\in I_r(\mathcal{C})$ we have $g=g_0+g_1t+\nu g_1t^2$, and the coefficient of $t^4$ in $wg$ is $\nu^2g_1$, so $g=g_0\in K$. Now $(d_0+d_1t+\nu d_1t^2)g_0=d_0g_0+d_1\sigma(g_0)t+\nu d_1g_0t^2$ lies in $\mathcal{C}$ for all $d_1$ if and only if $g_0=\sigma(g_0)$, i.e. $g_0\in F$.
\\ $(ii)$ Here $\mathcal{C}=\{d_0+d_1t+\nu\rho(d_0)t^2\}$ contains $t$ and $e=1+\nu t^2$. Recall that $t$ is a unit in $R/Rh$. Let $g\in I_l(\mathcal{C})$, and let $p_1=a_0+a_1t+\nu\rho(a_0)t^2$ and $p_2=b_0+b_1t+\nu\rho(b_0)t^2$ be the representatives of $gt$ and $ge$. Then $g=p_1t^{-1}$, and $ge=p_1t^{-1}+p_1t^{-1}\nu t^2=p_1t^{-1}+p_1\sigma(\nu)t$. Multiplying by $t$ on the right yields
$$b_0t+b_1t^2+\nu\rho(b_0)t^3=p_2t=p_1+p_1\sigma(\nu)t^2.$$
Comparing degrees gives $\nu\rho(a_0)=0$, so $a_0=0$ and $p_1=a_1t$. Then $p_1+p_1\sigma(\nu)t^2=a_1t+a_1\nu t^3$, and comparing coefficients gives $b_0=a_1$, $b_1=0$ and $\nu\rho(a_1)=\nu a_1$. Hence $g=p_1t^{-1}=a_1\in{\rm Fix}(\rho)$.

Conversely, for $c\in{\rm Fix}(\rho)$ we have $\nu\rho(cd_0)=c\nu\rho(d_0)$, so $c\mathcal{C}\subset\mathcal{C}$. The right idealiser is computed in the same way, using $tp_2=p_1+\sigma(\nu)t^2p_1$ for the representatives $p_1$, $p_2$ of $tg$ and $eg$; this yields $p_1=a_1t$, $\rho(\sigma^{-1}(a_1))=\sigma^{-1}(a_1)$ and $g=\sigma^{-1}(a_1)\in{\rm Fix}(\rho)$. Conversely, $(d_0+d_1t+\nu\rho(d_0)t^2)c=d_0c+d_1\sigma(c)t+\nu\rho(d_0)ct^2\in\mathcal{C}$ for $c\in{\rm Fix}(\rho)$.
\\ $(iii)$ Let $g\in I_l(\mathcal{C})$. Then $g=g1\in\mathcal{C}$ and $gt\in\mathcal{C}$, so $g\in K$.

Conversely, we have $K\mathcal{C}\subset\mathcal{C}$.

The right idealiser is then computed in the same way.
\\ $(iv)$ Let $g\in I_l(\mathcal{D}_2(h))$. As $1\in\mathcal{D}_2(h)$, we have $g=g_0'+g_1t+\gamma g_0''t^2$ with $g_0',g_0''\in F$. Since $t\in\mathcal{D}_2(h)$, $gt=g_0't+g_1t^2+\gamma g_0''t^3\in\mathcal{D}_2(h)$ gives $g_0''=0$, and since $\gamma t^2\in\mathcal{D}_2(h)$, $g\gamma t^2=g_0'\gamma t^2+g_1\sigma(\gamma)t^3\in\mathcal{D}_2(h)$ gives $g_1=0$. So $g=g_0'\in F$, and conversely $F\mathcal{D}_2(h)\subset\mathcal{D}_2(h)$. The right idealiser is computed in the same way, using $tg$ and $\gamma t^2g$.
\end{proof}

 By Lemma \ref{le:idealisers n2} $(i)$, thus $I_l(\mathcal{C})\cong\mathbb{F}_{121}$ and $I_r(\mathcal{C})\cong\mathbb{F}_{11}$.

\begin{proposition}\label{prop:new code F121}
The code $\mathcal{C}$ of Example \ref{ex:F121} is not equivalent to any of the codes $S_{2,1,2}(\eta,\rho',\mathbf{F}')$ or $D_{2,1,2}(\gamma,\mathbf{F}')$ of \cite[Definitions 4.5 and 4.8]{NeriSan2026} in $M_2(\mathbb{F}_{11})^3$.
\end{proposition}

\begin{proof}
These codes are constructed in $R/Rh'$ with $h'=\prod_{j=1}^3(t^2-\lambda_j')$ for pairwise distinct $\lambda_j'\in\mathbb{F}_{11}^\times$, and in our notation they are the codes $\mathcal{C}_{0,2}(h')$ with $\rho'\in{\rm Aut}(K)$, and the codes $\mathcal{D}_2(h')$. By Lemma \ref{le:idealisers n2} $(ii)$, $(iii)$ and $(iv)$, their left and right idealisers are isomorphic to each other. The left and right idealisers of $\mathcal{C}$ are not isomorphic, so $\mathcal{C}$ is not equivalent to any of them.
\end{proof}

\begin{remark}
 The argument does not depend on the specific values in Example \ref{ex:F121}: for $q$ odd, $n=2$, $\mu=1$, $r\geq 3$, $l=2$, $i_0=1$ and $\rho=id$, every $\nu$ satisfying the criterion of Proposition \ref{prop:n2} gives an MSRD code with idealisers $K$ and $F$, which is not equivalent to any of the codes of \cite[Definitions 4.5 and 4.8]{NeriSan2026} with the same parameters. This is consistent with \cite[Table 1]{NeriSan2026}, whose formulas give isomorphic left and right idealisers for all listed families with these parameters.
\end{remark}

\section{A code construction that generalises both $\mathcal{C}_{i_0,l}(h)$ and $D_{n,s\ell,k}(\gamma,\mathbf{F})$}\label{subsec:common}

 We now present a code construction that  generalises both the codes $\mathcal{C}_{i_0,l}(h)$ and the codes $D_{n,s\ell,k}(\gamma,\mathbf{F})$ from \cite[Definition 4.8]{NeriSan2026}.

  We assume again that Hypothesis \ref{hyp:h} holds and that all blocks of $h$ have the same size $\mu:=m_1=\dots=m_r$, so that $N=rk$, ${\rm deg}(h)=N\mu$.
 As before, let $1\leq l<N$ and $i_0\in\{0,\dots,l\mu-1\}$.

 Let $V\subset K\times K$ be an $F_0$-subspace with ${\rm dim}_{F_0}V=[K:F_0]$. Define the set
$$P_{i_0,l}(V)=\Big\{\sum_{i\not=i_0,\,0\leq i\leq l\mu-1}d_it^i+xt^{i_0}+yt^{l\mu}\Big|\, d_i\in K,\ (x,y)\in V\Big\},$$
and let $\mathcal{C}_{i_0,l}(V,h)$ be the image of $P_{i_0,l}(V)$ in $R/Rh\cong\prod_{j=1}^rM_k(B_j)$.

 \begin{lemma} $\mathcal{C}_{i_0,l}(V,h)\subset \prod_{j=1}^rM_k(B_j)$ is an $F_0$-linear sum-rank metric code of dimension
 $$l\mu[K:F_0]=lk[B:F_0].$$
 \end{lemma}

\begin{proof}
  Let $\Phi: K^{l\mu-1}\times V\to R/Rh$ be the map that maps  $((d_i)_{i\not=i_0},(x,y))\in K^{l\mu-1}\times V$ to the image of the corresponding element of $P_{i_0,l}(V)$ in $R/Rh$. Then $\Phi$ is $F_0$-linear and  injective: every skew polynomial in $P_{i_0,l}(V)$ has degree at most $l\mu<N\mu={\rm deg}(h)$. Hence ${\rm dim}_{F_0}\mathcal{C}_{i_0,l}(V,h)=(l\mu-1)[K:F_0]+[K:F_0]=l\mu[K:F_0]$.
\end{proof}

Recall that
$$D_{l,i_0}(h)=\{s_{i_0} \,|\, s \text{ a monic right divisor of } h \text{ of degree } l\mu \text { such that } s_{i_{0} }\not=0\}.$$
We obtain the following criterium on when the code is a MSRD code. The proof is analogous to the one of Theorem \ref{thm:MSRD}.

\begin{theorem}\label{thm:common}
Suppose that $x\not=0$ for all $(x,y)\in V$ with $y\not=0$, or that $i_0=0$.
     The $F_0$-linear sum-rank metric code $\mathcal{C}_{i_0,l}(V,h)$ is an MSRD code with minimum distance $N-l+1$ if and only if
 $$xy^{-1}\not\in D_{l,i_0}(h)$$
 for all $(x,y)\in V$, $y\not=0.$
\end{theorem}

\begin{proof}
By Corollary \ref{cor:weight} and Proposition \ref{prop:Singleton}, $\mathcal{C}_{i_0,l}(V,h)$ is an MSRD code with minimum distance $N-l+1$ if and only if $P_{i_0,l}(V)$ contains no right divisor of $h$ of degree $l\mu$. Every right divisor of $h$ of degree $l\mu$ is of the form $cs(t)$ with $c\in K^\times$ and $s(t)\in R$ monic.

Since the coefficients of $t^i$, $i\not=i_0$, $i<l\mu$, can be chosen arbitrarily in $P_{i_0,l}(V)$, we have $cs(t)\in P_{i_0,l}(V)$ if and only if $(cs_{i_0},c)\in V$. There exist  $c\in K^\times$ and some $s(t)\in R$ with  $cs(t)\in P_{i_0,l}(V)$,
    if and only if there is $(x,y)\in V$ with $y\not=0$ and $xy^{-1}=s_{i_0}\in D_{l,i_0}(h)$. This proves the assertion.
\end{proof}

\begin{remark}
$(i)$ For $V=\{(d,\nu\rho(d))| d\in K\}$ with $\nu\in K^\times$, we obtain $\mathcal{C}_{i_0,l}(V,h)=\mathcal{C}_{i_0,l}(h)$.
In this case,
 Theorem \ref{thm:common} is Theorem \ref{thm:MSRD}$(ii)$, since  $y=\nu\rho(d)\not=0$ forces $d\not=0$, $xy^{-1}=d/(\nu\rho(d))$ is nonzero.
 The nonzero $i_0$th coefficients are exactly the elements of $D_{l,i_0}(h)$.
\\ $(ii)$ Let $L'\subset K$ be a subfield with $[K:L']=2$, $\gamma\in K^\times$ and $V=L'\times\gamma L'$. Then $\mathcal{C}_{0,l}(V,h)$ is the code $D_{n,s\ell,k}(\gamma,\mathbf{F})$ of \cite[Definition 4.8]{NeriSan2026}.

  Since $h(0)\not=0$, every monic right divisor of $h$ has nonzero constant coefficient, and  the code is an MSRD code if and only if $\gamma^{-1}L'^\times\cap D_{l,0}(h)=\emptyset$ (Theorem \ref{thm:common}). We note that this improves on the norm condition \cite[Theorem 4.10]{NeriSan2026} which is a sufficient condition for the code to be MSRD.
\end{remark}

Suppose that $x\not=0$ for all $(x,y)\in V$ with $y\not=0$. For such $(x,y)$, $xy^{-1}$ is the $i_0$th coefficient of a monic right divisor of $h$ of degree $l\mu$ if and only if $xy^{-1}\in D_{l,i_0}(h)$, and by Lemma \ref{le:fibres} this holds if and only if $N_{K/E_g}(xy^{-1})\in N_{K/E_g}(D_{l,i_0}(h))$, where $g={\rm gcd}(n,l\mu-i_0)$. So the criterion of Theorem \ref{thm:common} can again be rewritten using norms.

\begin{corollary}\label{cor:norm2}
Suppose that $x\not=0$ for all $(x,y)\in V$ with $y\not=0$. Then the $F_0$-linear sum-rank metric code $\mathcal{C}_{i_0,l}(V,h)$ is an MSRD code with minimum distance $N-l+1$ if and only if
$$N_{K/E_g}(xy^{-1})\not\in N_{K/E_g}(D_{l,i_0}(h))$$
for all $ (x,y)\in V $ with $ y\not=0$.
\end{corollary}

We can also generalise other previous results to this setting.
For instance, the proof of Theorem \ref{thm:idealisers} can be generalised nearly verbatim and yields the idealisers of the codes $\mathcal{C}_{i_0,l}(V,h)$, under some small restrictions on the choice of $V$.

Let $\pi_1,\pi_2:K\times K\to K$, $\pi_1((x_1,x_2))=x_1$ and $\pi_2((x_1,x_2))=x_2$ be the canonical projections.

\begin{theorem}\label{thm:idealisers common}
Assume
that $h$ has blocks of equal size $\mu$, with $l\mu\geq 3$ and $2l\leq N$.
Let
$\mathcal{C}=\mathcal{C}_{i_0,l}(V,h)$. Suppose that the following holds.
 \\ (i) $\pi_2(V)\not=0$;
 \\ (ii) when  $i_0=0$,  also $\pi_1(V)\not=0$.
 \\
  Then we have
$$I_l(\mathcal{C})=\{c+Rh| c\in K \text{ and } (cx,cy)\in V \text{ for all } (x,y)\in V\},$$
$$I_r(\mathcal{C})=\{c+Rh| c\in K \text{ and } (x\sigma^{i_0}(c),y\sigma^{l\mu}(c))\in V \text{ for all } (x,y)\in V\}.$$
\end{theorem}

\begin{proof}
 We again identify every element of $R/Rh$ with its representative $p(t)=\sum_{i=0}^{N\mu-1}p_it^i$  of degree less than $N\mu$. Then an element of $R/Rh$ lies in $\mathcal{C}$ if and only if its representative $p(t)=\sum_{i=0}^{N\mu-1}p_it^i$ has degree at most $l\mu$ and $(p_{i_0},p_{l\mu})\in V$.

 In particular, this means that $t^j\in\mathcal{C}$ for all $j\in J=\{1,\dots,l\mu-1\}\setminus\{i_0\}$, and $J\not=\emptyset$ since $l\mu\geq 3$.

 Choose $(x,y)\in V$ with $y\not=0$, and put $e=xt^{i_0}+yt^{l\mu}\in\mathcal{C}$. Note that $2l\mu\leq N\mu$.
We first show that every $g\in I_l(\mathcal{C})$ and every $g\in I_r(\mathcal{C})$ lies in $K$.

\emph{Case 1: $i_0\not=0$.} Then $1\in\mathcal{C}$. Let $g\in I_l(\mathcal{C})$. Then $g=g1\in\mathcal{C}$, so $g=\sum_{i=0}^{l\mu}g_it^i$. For $j\in J$, the product $gt^j$ has degree less than $2l\mu\leq N\mu$ and lies in $\mathcal{C}$, and its coefficient of $t^{l\mu+j}$ is $g_{l\mu}$. Hence we immediately get that $g_{l\mu}=0$.

Suppose that $g\not\in K$, and let $i\geq 1$ be the maximal $i$ such that $g_i\not=0$; then $i\leq l\mu-1$. The product
$$ge=\sum_{a=0}^{l\mu-1}g_a\sigma^a(x)t^{a+i_0}+\sum_{a=0}^{l\mu-1}g_a\sigma^a(y)t^{a+l\mu}$$
has degree less than $2l\mu$ and lies in $\mathcal{C}$. Its coefficient of $t^{l\mu+i}$ is $g_i\sigma^i(y)$: the first sum on the r.h.s. would require $a=l\mu+i-i_0>i$, so that $g_a=0$. As $l\mu+i>l\mu$, we get $g_i\sigma^i(y)=0$, a contradiction. Hence $g\in K$.

For $g\in I_r(\mathcal{C})$ we argue in the same way with $t^jg$ and $eg$, whose coefficients of $t^{l\mu+j}$ and $t^{l\mu+i}$ are $\sigma^j(g_{l\mu})$ and $y\sigma^{l\mu}(g_i)$.

\emph{Case 2: $i_0=0$.} Then $t^j\in\mathcal{C}$ for $1\leq j\leq l\mu-1$. As $\hat h(0)\not=0$, we can write $h=tu+\hat h(0)$ with $u\in F[t]$ monic of degree $N\mu-1$, so $t$ is a unit in $R/Rh$ with inverse $-\hat h(0)^{-1}u+Rh$. By assumption, we may choose $(x,y)\in V$ with $x\not=0$ and $y\not=0$: if $(x_1,y_1),(x_2,y_2)\in V$ with $x_1\not=0$ and $y_2\not=0$, one of $(x_1,y_1)$, $(x_2,y_2)$, $(x_1+x_2,y_1+y_2)$ has both coordinates nonzero.

Let $g\in I_l(\mathcal{C})$ and let $p_1=\sum_{i=0}^{l\mu}a_it^i\in\mathcal{C}$ be the representative of $gt$. Since $p_1t$ has degree at most $l\mu+1<N\mu$, it is the representative of $gt^2\in\mathcal{C}$, so $a_{l\mu}=0$. Then $p_1t^{l\mu-2}$ has degree less than $2l\mu$ and is the representative of $gt^{l\mu-1}\in\mathcal{C}$, so $a_i=0$ for all $i>2$. Hence $p_1=a_0+a_1t+a_2t^2$ and
$$g=p_1t^{-1}=a_0t^{-1}+a_1+a_2t.$$
Now $ge=a_0\sigma^{-1}(x)t^{-1}+q$, where $q=a_0\sigma^{-1}(y)t^{l\mu-1}+a_1x+a_1yt^{l\mu}+a_2\sigma(x)t+a_2\sigma(y)t^{l\mu+1}$ has degree at most $l\mu+1$. Since $a_0\sigma^{-1}(x)t^{-1}+Rh=-a_0\sigma^{-1}(x)\hat h(0)^{-1}u+Rh$ and $l\mu+1<N\mu-1$ (as $(N-l)\mu\geq l\mu\geq 3$), the representative of $ge$ has degree $N\mu-1>l\mu$ unless $a_0\sigma^{-1}(x)=0$. As $ge\in\mathcal{C}$, we get $a_0=0$.

Then $ge=q$ has coefficient $a_2\sigma(y)$ at $t^{l\mu+1}$, so $a_2=0$, and $g=a_1\in K$.

Now let $g\in I_r(\mathcal{C})$, and let $p_1=\sum_{i=0}^{l\mu}a_it^i\in\mathcal{C}$ be the representative of $tg$. Since $tp_1=\sum_{i=0}^{l\mu}\sigma(a_i)t^{i+1}$ has degree at most $l\mu+1<N\mu$, it is the representative of $t^2g\in\mathcal{C}$, so $\sigma(a_{l\mu})=0$, i.e. $a_{l\mu}=0$. Then $t^{l\mu-2}p_1=\sum_{i=0}^{l\mu-1}\sigma^{l\mu-2}(a_i)t^{i+l\mu-2}$ has degree less than $2l\mu$ and is the representative of $t^{l\mu-1}g\in\mathcal{C}$, so $a_i=0$ for all $i>2$. Hence $p_1=a_0+a_1t+a_2t^2$, and
$$g=t^{-1}p_1=\sigma^{-1}(a_0)t^{-1}+\sigma^{-1}(a_1)+\sigma^{-1}(a_2)t.$$
Using $t^{l\mu}bt^{-1}=\sigma^{l\mu}(b)t^{l\mu-1}$ for $b\in K$, we obtain
$$eg=x\sigma^{-1}(a_0)t^{-1}+q',$$
where
$$q'=y\sigma^{l\mu-1}(a_0)t^{l\mu-1}+x\sigma^{-1}(a_1)+y\sigma^{l\mu-1}(a_1)t^{l\mu}+x\sigma^{-1}(a_2)t+y\sigma^{l\mu-1}(a_2)t^{l\mu+1}$$
has degree at most $l\mu+1$. As before, the representative of $eg$ has degree $N\mu-1>l\mu$ unless $x\sigma^{-1}(a_0)=0$. As $eg\in\mathcal{C}$ and $x\not=0$, we get $a_0=0$. Then $eg=q'$ has coefficient $y\sigma^{l\mu-1}(a_2)$ at $t^{l\mu+1}$, so $a_2=0$, and $g=\sigma^{-1}(a_1)\in K$.

Finally, let $c\in K$. For $p=\sum_{i\not=i_0}d_it^i+x't^{i_0}+y't^{l\mu}\in P_{i_0,l}(V)$ we have
$$cp=\sum_{i\not=i_0}cd_it^i+cx't^{i_0}+cy't^{l\mu},\quad pc=\sum_{i\not=i_0}d_i\sigma^i(c)t^i+x'\sigma^{i_0}(c)t^{i_0}+y'\sigma^{l\mu}(c)t^{l\mu}.$$
Thus $c\mathcal{C}\subset\mathcal{C}$ if and only if $(cx',cy')\in V$ for all $(x',y')\in V$, and $\mathcal{C}c\subset\mathcal{C}$ if and only if $(x'\sigma^{i_0}(c),y'\sigma^{l\mu}(c))\in V$ for all $(x',y')\in V$.
\end{proof}

\begin{remark}
$(i)$ When $V=\{(d,\nu\rho(d))| d\in K\}$ with $\nu\not=0$, then Theorem \ref{thm:idealisers common} is Theorem \ref{thm:idealisers}: $(cd,c\nu\rho(d))\in V$ means $c\nu\rho(d)=\nu\rho(cd)$, and $(d\sigma^{i_0}(c),\nu\rho(d)\sigma^{l\mu}(c))\in V$ means $\nu\rho(d)\sigma^{l\mu}(c)=\nu\rho(d\sigma^{i_0}(c))$.
\\ $(ii)$ When $V=L'\times\gamma L'$ as in the definition of $D_{n,s\ell,k}(\gamma,\mathbf{F})$, we obtain $I_l(\mathcal{C})\cong I_r(\mathcal{C})\cong L'$, as in Lemma \ref{le:idealisers D}, since $cL'\subset L'$ if and only if $c\in L'$, and $\sigma^{l\mu}(L')=L'$.
\\ $(iii)$ In general, $\{c\in K| cV\subset V\}$ is a subfield of $K$ containing $F_0$. So both idealisers of $\mathcal{C}_{i_0,l}(V,h)$ are isomorphic to subfields of $K$.
\end{remark}

For instance, let $F$ be a field with a discrete valuation, and let us assume the setup from  Section \ref{subsec:valued}. Then  we again obtain a result on MSRD codes over $F$.

\begin{corollary}\label{cor:common valued}
Let $F$, $\mathcal{O}_F$, $\pi$, $\mathcal{O}$ and $v$ be as in Section \ref{subsec:valued}. Suppose that Hypothesis \ref{hyp:h} holds and that additionally we have  $\hat h_1,\dots,\hat h_r\in\mathcal{O}_F[x]$. Let $h$ have blocks of equal size.

If $v(x)<v(y)$ for all $(x,y)\in V$ with $y\not=0$, then $\mathcal{C}_{i_0,l}(V,h)$ is an MSRD code with minimum distance $N-l+1$ for all $1\leq l<N$ and all $i_0\in\{0,\dots,l\mu-1\}$.
\end{corollary}

\begin{proof}
By Lemma \ref{le:Gauss}, every monic right divisor $s$ of $h$ lies in $\mathcal{O}[t;\sigma]$, so $v(s_{i_0})\geq 0$. On the other hand $v(xy^{-1})<0$ for all $(x,y)\in V$ with $y\not=0$. Now we can simply apply Theorem \ref{thm:common} which proves the assertion.
\end{proof}

 Broadly speaking, every $F_0$-subspace of $K\times K$ of dimension $[K:F_0]$ thus yields an  $F_0$-linear sum-rank metric code, and we also have a tractable condition that checks when this code is a MSRD code.

 For instance we could choose two $F_0$-linear maps $\epsilon,\varphi:K\to K$ such that the map $K\to K\times K$, $d\mapsto (\epsilon(d),\varphi(d))$ is injective, and put $V=\{\epsilon(d),\varphi(d) \,|\,d\in K \}$. We can also choose other subfields $L'$ and use $L'\times \gamma L'$, or use mixtures of both ideas.

This construction should yield many new families which will be explored in another paper, to keep the current one within reasonable length.

\section{Disclosure statement}

\subsection*{Funding sources} N/A

\subsection*{Disclosure of potential conflicts of interest} The author has no relevant financial or non-financial interests to disclose.

\subsection*{Data Availability Statement} No data were generated or used for this research.

\subsection*{Declaration of generative AI and AI-assisted technologies in the manuscript preparation process}

 The author used Claude 5.5  (Anthropic)  to check all proofs and to proofread the paper.
Apart from the ones listed in the following, all the results and ideas are the author's own.
Claude 5.5 (Anthropic) found Examples \ref{ex:Q7} and \ref{ex:Q5}. The author got stuck with Case 1 of Theorem \ref{thm:idealisers} and got help from Claude. Proposition \ref{prop:n2} and the idealisers from Theorem \ref{thm:idealisers common}  were also computed with the help of Claude and then all checked and rewritten  (it was clear that the tedious methodology of the proof of Theorem \ref{thm:idealisers} would work in this setting as well).

The author takes full responsibility for the correctness and content of the paper. She supports the Leiden Declaration on Artificial Intelligence and Mathematics.

\newcommand{\etalchar}[1]{$^{#1}$}
\providecommand{\bysame}{\leavevmode\hbox to3em{\hrulefill}\thinspace}
\providecommand{\MR}{\relax\ifhmode\unskip\space\fi MR }
\providecommand{\MRhref}[2]{%
  \href{http://www.ams.org/mathscinet-getitem?mr=#1}{#2}
}
\providecommand{\href}[2]{#2}


\begin{thebibliography}{DBU{\etalchar{+}}21}



\bibitem[Alb2018]{A} A. A. Albert, ``Modern higher algebra''. Courier Dover Publications, 2018.


\bibitem[AugLR2018]{ALR} D. Augot, P. Loidreau, G. Robert, \emph{Generalized Gabidulin codes over fields of any characteristic.} Designs Codes and Cryptography 86 (8) (2018), 1807-1848.
     \verb#https://doi.org/10.1007/s10623-017-0425-6#

\bibitem[Beelenetal]{BPR} P. Beelen, S. Puchinger, J. Rosenkilde, \emph{Twisted Reed-Solomon codes}. IEEE Trans. Inform. Theory 68 (5) (2022), 3047--3061.

 \bibitem[Brown2018]{BPhD} C. Brown,
  \emph{Petit algebras and their automorphisms}, PhD Thesis, University of Nottingham, 2018. 	\verb#https://eprints.nottingham.ac.uk/49613/#


     \bibitem[BrownPum2018]{BP}  C. Brown,  S. Pumpl\"un, \emph{The automorphisms of Petit's algebras}.
  Comm. Algebra  46 (2) (2018), 834-849.

\bibitem[BrowPum2018]{brown2018nonassociative} C. Brown, S. Pumpl\"un,
 \emph{How a nonassociative algebra reflects the properties of a skew polynomial.}
  Glasgow Mathematical Journal (Nov. 2019).
\\   \verb#https://doi.org/10.1017/S0017089519000478#


\bibitem[Car2017]{CaB} X. Caruso, J. Le Borgne \emph{A new faster algorithm for factoring skew polynomials over finite fields.} Journal of Symbolic Computation 79 (2), March–April 2017, 411-443.

\bibitem[Gab1985]{Gabidulin} E. M. Gabidulin, \emph{Theory of codes with maximum rank distance.} Problems of Information Transmission 21 (1985), 1–12.


\bibitem[GomLN2019]{GLN18} J. G\`{o}mez-Torrecillas,  F. J. Lobillo,; G. Navarro, \emph{Computing the bound of an Ore polynomial.
 Applications to factorization.} J. Symbolic Comput. 92 (2019), 269-297.


\bibitem[Jac1996]{J96} N.~Jacobson, ``Finite-dimensional division algebras over fields.'' Springer
Verlag, Berlin-Heidelberg-New York, 1996.


\bibitem[LavrSh2013]{LS} M.~Lavrauw, J.~Sheekey, \emph{Semifields from skew-polynomial rings}. Adv. Geom. 13 (4) (2013), 583-604.

\bibitem[LunTrom2018]{LTZ} G. Lunardon, R. Trombetti, Y. Zhou, \emph{Generalized twisted Gabidulin codes}. J. Combinatorial Theory, Series A, 159 (2018), 79-106.


\bibitem[LobSanSh2026]{NewS}  F.J. Lobillo, P. Santonastaso, J.~Sheekey, \emph{Quotients of skew polynomial rings: new constructions of
division algebras and MRD codes}. J. Algebra 691 (2026), 648-693.



\bibitem[Matr2018]{Matr2018} U. Mart\'{i}nez-Pe\~{n}as, \emph{Skew and linearized Reed–Solomon codes and maximum sum rank distance codes over any division ring.} J.  Algebra
504 (2018), 587–612.



\bibitem[Neri2022]{Neri2022} A. Neri, \emph{Twisted linearized Reed–Solomon codes: a skew polynomial
framework}. Journal of Algebra 609 (2022), 792–839.

\bibitem[NeriSan2026]{NeriSan2026} A. Neri and P. Santonastaso, \emph{Skew polynomial representations of matrix algebras and applications to coding theory.} Journal of the LMS 114 (5) (2026).

\bibitem[Ore1933]{O1} O. Ore, \emph{Theory of noncommutative polynomials.} Annals of Math. 34 (3) (1933), 480-508.

\bibitem[Owen2021]{Owen2021} A. Owen, \emph{On the right nucleus of Petit algebras.} PhD Thesis, University of Nottingham, 2021. Online at arXiv:2206.09436 [math.RA].


\bibitem[Pet1966]{P66} J.-C.~Petit, \emph{Sur certains quasi-corps g\'{e}n\'{e}ralisant un type d'anneau-quotient}.
 S\'{e}minaire Dubreil. Alg\`{e}bre et th\'{e}orie des nombres 20 (1966-67), 1-18.

 \bibitem[Pum2026]{Pumpluen2026} S. Pumpl\"un,  \emph{A skew polynomial framework for constructing division algebras and linear maximum rank distance  codes.} Preprint 2026.
      \verb#http://arxiv.org/abs/2606.18371#

 \bibitem[Pum2025]{Pum2025} S. Pumpl\"un,  \emph{The isotopy classes of Petit division algebras.}
 Preprint 2026.
 \verb#arXiv:2511.18451#


 \bibitem[PumThom2022]{PT} S. Pumpl\"un, D. Thompson, \emph{The norm of a skew polynomial.}
 J. Algebra and Representation Theory 25 (2022), 869–887.
\\
 \verb#https://doi.org/10.1007/s10468-021-10051-z#

 \bibitem[PumThom2023]{PT2} S. Pumpl\"un, D. Thompson,  \emph{Division algebras and MRD codes from skew polynomials.}
   Glasgow Math. Journal 65 (2) (2023), 480--500.
  \verb#https://doi.org/10.1017/S001708952300006X#



\bibitem[SanZul2025]{SanZul2025} P. Santonastaso, F. Zullo, \emph{Invariants for sum-rank metric codes.} Annali di Matematica Pura ed Applicata (2025).

\bibitem[Sch1995]{Sch} R. D.~Schafer, ``An Introduction to Nonassociative Algebras.'' Dover Publ., Inc., New York, 1995.

\bibitem[Scha1885]{S} W. Scharlau, ``Quadratic and Hermitian Forms.'' Springer-Verlag, Berlin Heidelberg New York
Tokyo, 1985.


\bibitem[Sheek2019]{Sheekey}  J.~Sheekey
\emph{New semifields and new MRD codes from skew polynomial rings}, September 2019, Journal of the LMS
DOI: 10.1112/jlms.12281

\bibitem[Sheek2016]{Sheekey16} J. Sheekey, \emph{A new family of linear maximum rank distance codes.} Advances in Mathematics of Communications (AMC) 10 (2016), 475-488.
     \verb#https://doi.org/10.3934/amc.2016019#

\bibitem[Thom2021]{DT2020} D. Thompson, \emph{New classes of nonassociative division algebras and MRD codes.} PhD Thesis, University of Nottingham, 2021.
\verb#http://eprints.nottingham.ac.uk/64396/#


\end{thebibliography}
\end{document}